# Censoring-Adjusted Pairwise Decomposition of Brier-Risk Differences Between Survival Prediction Models: The UDAM Framework

Preprint. This manuscript has not been peer reviewed.

Eiji Nakatani, Ph.D.[1], Hiroya Hashimoto, Ph.D.[2]

**ORCID:**
Eiji Nakatani, 0000-0002-4876-446X
Hiroya Hashimoto, 0000-0003-1865-4953

1. Laboratory of Biostatistics, NHO Nagoya Medical Center, Nagoya, Japan.
2. Department of Biostatistics, Nagoya University Graduate School of Medicine, Nagoya, Japan.

**Corresponding author:**
Eiji Nakatani, Ph.D.
Laboratory of Biostatistics, Clinical Research Center,
NHO Nagoya Medical Center, Nagoya, Japan.
Email: nakatani.eiji.int@gmail.com

**Abstract**

A difference in overall Brier risk does not explain why survival prediction rules differ. We extend Brier-UDAM (uncertainty, dispersion, alignment, and mean bias) for paired comparisons to right-censored outcomes. A common Hájek-normalized inverse-probability-of-censoring weighted empirical measure yields an exact finite-sample decomposition into mean-bias, dispersion, and alignment contrasts. We derive exact expressions for component-specific limiting biases under censoring-model misspecification and show that these biases can cancel in the total contrast. In simulations, bias was small and coverage of 95% intervals averaged across scenarios and estimands was near nominal under independent censoring and correctly specified conditional adjustment. With covariate-dependent censoring and misspecified marginal adjustment, component biases persisted and average percentile-bootstrap coverage decreased from 86.4% to 71.0% as sample size increased from 300 to 1,000. A distinct-rule diagnostic with zero signed mean errors illustrated nonnominal coverage of the mean-bias contrast. In the Mayo Clinic primary biliary cholangitis data, integrated Brier-risk contrasts were small while dispersion and alignment contributions partly offset one another. The framework separates exact algebraic additivity from the assumptions required for valid recovery of population contrasts under censoring: accurate estimation of the total need not imply accurate estimation of its components.

# 1. Introduction

The Brier score measures prediction error on the probability scale and is widely used to evaluate survival prediction models.[1-3] Its time-specific form compares predicted event probability with event status at a prespecified horizon; integration over a clinically relevant interval summarizes predictive accuracy across follow-up.[2,3] Graf et al. introduced inverse-probability-of-censoring weighting (IPCW) for time-dependent Brier scores under independent censoring,[2] and Gerds and Schumacher extended it to covariate-dependent censoring under conditional independence.[3] These studies also related overall risk to irreducible outcome variation and squared deviation from the true conditional risk. Gerds and Schumacher established consistency under suitable adjustment and examined bias under misspecified marginal adjustment. Prediction-error curves provide an established framework for comparing survival prediction rules, including random survival forests.[4]

An overall Brier-risk difference does not reveal the respective contributions of mean-level prediction error, prediction dispersion, and alignment with underlying risk. Classical Brier-score decompositions offer useful perspectives.[5,6] The observable pairwise identity is the difference between two covariance decompositions described by Yates.[6] Our binary Brier-UDAM framework provides a latent-risk interpretation without requiring estimation of individual-level latent risk for the contrasts.[7] Prince et al. describe an uncensored calibration–refinement decomposition grouped by predicted probabilities,[8] distinct from the paired contrasts considered here.

At a fixed horizon the algebra reduces to the binary setting, but censoring can obscure event status. The required moments must be recovered from observed data, and conventional unnormalized IPCW does not generally define a finite-sample probability measure for variances and covariances. We use the IPCW Brier score normalized by the total weight, as in Prince et al.,[8] and calculate all component contrasts under the same empirical probability measure, preserving exact finite-sample additivity. Previous studies show that inappropriate censoring adjustment can distort overall prediction error and model comparisons.[3,8-10] We examine how such distortions propagate into the individual contrasts and may cancel in their sum.

We develop time-specific and integrated component estimation, derive limiting biases under censoring-model misspecification, evaluate finite-sample estimation and bootstrap inference, and illustrate the framework using the Mayo Clinic primary biliary cholangitis data. The contribution is the censoring-adjusted component analysis, not a new squared-error identity, censoring-weight estimator, or overall prediction score.

# 2. Methods

Section 2.1 reviews survival Brier risk and IPCW, Section 2.2 reviews binary Brier-UDAM, and Section 2.3 develops the survival extension. Quantities without hats denote population targets and those with hats denote estimators. “Brier risk” denotes a population expectation and “Brier score” an empirical prediction-error quantity.

## 2.1 Established Brier-risk and IPCW framework

### 2.1.1 Time-specific and integrated Brier risk

Let $T$ denote the event time and $X$ a vector of baseline predictors. For a fixed prediction horizon $t$, define $Y_t = I(T \le t)$, where $Y_t$ indicates whether the event has occurred by time $t$. For prediction rule $k$, let $p_k(t, X) \in [0, 1]$ denote the predicted cumulative event probability by time $t$. The corresponding time-specific population Brier risk is

$$R_k(t) = E\left[\left\{Y_t - p_k(t, X)\right\}^2\right].$$

This event-probability formulation is algebraically equivalent to the conventional survival-probability formulation used in previous work.[2,3] Specifically, if $S_k(t, X) = 1 - p_k(t, X)$, then

$$\left\{Y_t - p_k(t, X)\right\}^2 = \left\{I(T > t) - S_k(t, X)\right\}^2.$$

To summarize predictive performance over a prespecified interval $[\tau_L, \tau_U]$, define the uniformly weighted integrated Brier risk for prediction rule $k$ as

$$IBR_k = \frac{1}{\tau_U - \tau_L} \int_{\tau_L}^{\tau_U} R_k(t)dt.$$

### 2.1.2 Identification and conventional IPCW estimation under right censoring

Let $C$ denote the right-censoring time. For individual $i$, the observed data are

$$O_i = \left(\tilde{T}_i, \delta_i, X_i, Z_i\right),$$

where $\tilde{T}_i = \min(T_i, C_i)$ and $\delta_i = I(T_i \le C_i)$. Here, $X_i$ denotes the predictors entering the candidate prediction rules, whereas $Z_i$ denotes the covariates used to model the censoring distribution. For conditional censoring adjustment, we assume that $X_i$ is contained in $Z_i$, with $Z_i$ additionally including any baseline covariates required to justify conditional independent censoring. If the censoring time is independent of Z, $G(u|Z)$ reduces to the marginal censoring survival function $G(u)$.

At prediction horizon $t$, the binary outcome $Y_{i,t} = I(T_i \le t)$ is observed in either of two situations. If $\tilde{T}_i \le t$ and $\delta_i = 1$, then the event is known to have occurred by time $t$. If $\tilde{T}_i > t,$ then the individual is known to remain event-free at time $t$. For individuals censored at or before $t$, $Y_{i,t}$ is unobserved.

Let

$$G(u|Z) = P(C > u|Z)$$

denote the conditional censoring survival function. We assume conditional independent censoring,

$$T \perp C|Z.$$

Thus, conditional on $Z$, the censoring time provides no additional information about the event time. The covariates $Z$ must therefore contain sufficient information to account for dependence between the event and censoring processes. We additionally assume positivity of follow-up over the prespecified evaluation interval. Specifically, for some constant $\epsilon > 0$,

$$\inf\nolimits_{u \in [0,\tau_U],\, z \in \mathcal{Z}} G(u|z) \geq \epsilon,$$

where $\mathcal{Z}$ denotes the relevant covariate support.

This condition ensures that the inverse censoring weights remain well defined and that the relevant full-data moments are identifiable over the evaluation interval. Positivity also defines the identifiable follow-up region; outside that region, features of the latent event-time distribution cannot be recovered from censored data, and strict propriety is correspondingly restricted.[11] This restriction is distinct from the loss of propriety that can arise when a marginal censoring model is used despite covariate-dependent censoring.[9,10]

At an observed event time, the censoring survival probability is evaluated using the left limit, $G\left(\tilde{T}_i - |Z_i\right),$ in accordance with the usual product-limit convention. If the conditional distributions of $T$ and $C$ have no common atoms for almost every $Z$, the two censoring-survival conventions agree almost surely at observed event times.

For marginal Kaplan–Meier weighting, a sufficient assumption for recovering the joint moments of outcomes and predictions is

$$C \perp (T,X).$$

Independence of the event and censoring times alone need not recover moments involving the predictors. When follow-up depends on baseline covariates, the conditional approach requires a censoring model and covariates sufficient for conditional independence.

For computation, define the observable event contribution by $Y_{i,t}^{\mathrm{obs}} = I\left(\delta_i = 1, \tilde{T}_i \leq t\right).$ For individuals censored at or before $t$, $Y_{i,t}^{obs}$ is set to zero by convention; this is only a computational convention, because these individuals receive zero IPCW weight and therefore do not contribute to the weighted empirical quantities.

For individual $i$ and prediction horizon $t$, define the IPCW recovery weight

$$W_i(t) = \frac{\delta_i I(\tilde{T}_i \leq t)}{G(\tilde{T}_i - | Z_i)} + \frac{I(\tilde{T}_i > t)}{G(t | Z_i)}.$$

The first term applies when the event is observed by time $t$, and the second term applies when the individual is known to remain event-free at time $t$. The censoring adjustment is defined independently of the candidate prediction rule. Under appropriate censoring assumptions, this forecast-independent construction targets the same population Brier risk for every candidate rule and avoids forecast-dependent weighting that can alter oracle rankings.[11]

This weighting structure follows the inverse-probability-of-censoring representation of the time-dependent Brier score introduced by Graf et al. and subsequently generalized by Gerds and Schumacher to conditional censoring models.[2,3] Let $\hat{G}(u|Z)$ denote an estimator of the censoring survival function. The estimated IPCW weight is

$$\hat{W}_i(t) = \frac{\delta_i I(\tilde{T}_i \leq t)}{\hat{G}(\tilde{T}_i - | Z_i)} + \frac{I(\tilde{T}_i > t)}{\hat{G}(t | Z_i)}.$$

## 2.2 Previously developed binary Brier-UDAM framework

In Brier-UDAM, U, D, A, and M denote uncertainty, dispersion, alignment, and mean bias.[7] We use $M$ for squared mean bias, $D$ for dispersion and $L = -2A$ for the contribution of alignment to risk, with $A = \mathrm{Cov}(r_t, p_k - r_t)$ for a single rule at a fixed horizon. Our contrast $\Delta$ subtracts rule 0 from rule 1, corresponding to first minus second in the binary notation $\Delta_{12}$.

### 2.2.1 Full-data structural decomposition for a single prediction rule

Define the true conditional cumulative event risk as $r_t(X) = P(T \leq t | X) = E(Y_t | X)$. Because $E\{Y_t - r_t(X) | X\} = 0$, the Brier risk can be expressed as

$$R_k(t) = E\left[\{Y_t - r_t(X)\}^2\right] + E\left[\{p_k(t, X) - r_t(X)\}^2\right].$$

The first term,

$$U(t) = E\left[\{Y_t - r_t(X)\}^2\right] = E[r_t(X)\{1 - r_t(X)\}],$$

is the irreducible uncertainty at time $t$. It depends only on the joint distribution of $(T, X)$ and is common to all prediction rules evaluated in the same target population. The second term, $E\left[\{p_k(t, X) - r_t(X)\}^2\right]$, quantifies the discrepancy between the predicted risk and the true conditional risk that depends on the prediction rule. Define $\mu(t) = E(Y_t) = E\{r_t(X)\}$ and $\mu_k(t) = E\{p_k(t, X)\}$. The model-dependent prediction error can be decomposed as

$$E\left[\{p_k(t, X) - r_t(X)\}^2\right] = M_k(t) + D_k(t) + L_k(t),$$

where

$$M_k(t) = \left[\mu_k(t) - \mu(t)\right]^2$$

is the mean-bias component,

$$D_k(t) = \text{Var}\{p_k(t, X)\} - \text{Var}\{r_t(X)\}$$

is the dispersion component, and

$$L_k(t) = -2\,\text{Cov}\left[r_t(X), p_k(t, X) - r_t(X)\right]$$

is the signed alignment contribution (−2 times the alignment covariance).

Accordingly,

$$R_k(t) = U(t) + M_k(t) + D_k(t) + L_k(t).$$

The mean-bias component is the squared difference between average predicted risk and the marginal event probability and therefore reflects only calibration-in-the-large. The dispersion component compares the variance of predicted and true conditional risks, whereas alignment captures covariance between latent risk and prediction error. Dispersion and alignment are signed and must be interpreted jointly with mean bias.

$$M_k(t) + D_k(t) + L_k(t) = E\left[\{p_k(t, X) - r_t(X)\}^2\right] \geq 0.$$

“Mean bias” here denotes this structural mean-level discrepancy, not statistical estimator bias or calibration across the full prediction range. A formal derivation of the full-data decomposition is provided in Theorem A1.

### 2.2.2 Pairwise decomposition of Brier-risk differences

Consider two prediction rules, denoted by $p_1(t, X)$ and $p_0(t, X)$. Define the time-specific Brier-risk contrast as

$$\Delta R(t) = R_1(t) - R_0(t).$$

Accordingly, $\Delta R(t) > 0$ indicates lower Brier risk for prediction rule 0, whereas $\Delta R(t) < 0$ indicates lower Brier risk for prediction rule 1.

Because the uncertainty component $U(t)$ is common to both prediction rules, it cancels from the contrast:

$$\Delta R(t) = \Delta M(t) + \Delta D(t) + \Delta L(t),$$

where

$$\Delta M(t) = M_1(t) - M_0(t),$$

$$\Delta D(t) = D_1(t) - D_0(t),$$

and

$$\Delta L(t) = L_1(t) - L_0(t).$$

The mean-bias contrast is

$$\Delta M(t) = \left[E\{p_1(t, X)\} - E(Y_t)\right]^2 - \left[E\{p_0(t, X)\} - E(Y_t)\right]^2.$$

The dispersion contrast is

$$\Delta D(t) = \text{Var}\{p_1(t, X)\} - \text{Var}\{p_0(t, X)\}.$$

The alignment contrast is

$$\Delta L(t) = -2\,\text{Cov}\left[r_t(X), p_1(t, X) - p_0(t, X)\right].$$

A positive $\Delta D(t)$ indicates greater prediction variance for rule 1 than rule 0, but its sign alone does not imply underdispersion, overdispersion, or superior predictive performance. $\Delta D(t)$ is therefore a signed diagnostic contribution. The alignment contrast $\Delta L(t)$ captures the covariance contribution of the prediction difference $p_1(t, X) - p_0(t, X)$ with the underlying conditional event risk and is identified through the observable representation in Section 2.2.3.

The individual component contrasts should not be interpreted as separate criteria of prediction-rule superiority. They should be interpreted jointly. Superiority with respect to squared prediction error is determined by the sign of the total contrast $\Delta R(t)$.

### 2.2.3 Observable representation of the alignment contrast

Although the alignment contrast is initially expressed in terms of the unobserved conditional risk $r_t(X)$, it admits an observable representation. Let $q_t(X) = p_1(t, X) - p_0(t, X)$. Because $q_t(X)$ is measurable with respect to $X$,

$$E\{Y_t q_t(X)\} = E\left[E\{Y_t q_t(X) | X\}\right] = E\{r_t(X) q_t(X)\}.$$

Moreover, $E(Y_t) = E\{r_t(X)\}$. Hence,

$$\text{Cov}\{Y_t, q_t(X)\} = \text{Cov}\{r_t(X), q_t(X)\},$$

and therefore

$$\Delta L(t) = -2\,\text{Cov}[Y_t, p_1(t, X) - p_0(t, X)].$$

This identity is central to the binary Brier-UDAM framework and is carried forward to the survival extension. It shows that the pairwise alignment contrast, and therefore the complete pairwise decomposition, can be identified without estimating the individual-level conditional event risk $r_t(X)$. The observable representation does not imply that the individual-level latent risk is observed or estimated. Rather, it identifies the pairwise covariance contrast through population moments involving the observed event indicator. No auxiliary reference model for the latent risk is required. The formal result is stated in Theorem A2.

## 2.3 Proposed extension to right-censored survival outcomes

The proposed survival extension retains the fixed-horizon binary UDAM algebra but addresses two additional features: recovery of the required moments under right censoring and coherent integration of horizon-specific contrasts over time.

### 2.3.1 Integrated pairwise decomposition

We first define the contrasts under uniform weighting over the prespecified evaluation interval.

The corresponding pairwise integrated Brier-risk contrast is $\Delta IBR = IBR_1 - IBR_0$. Equivalently, $\Delta IBR = \frac{1}{\tau_U - \tau_L} \int_{\tau_L}^{\tau_U} \Delta R(t) dt$.

Define

$$\Delta \mathrm{IM} = \frac{1}{\tau_U - \tau_L} \int_{\tau_L}^{\tau_U} \Delta M(t) dt,$$

$$\Delta ID = \frac{1}{\tau_U - \tau_L} \int_{\tau_L}^{\tau_U} \Delta D(t) dt,$$

and

$$\Delta IL = \frac{1}{\tau_U - \tau_L} \int_{\tau_L}^{\tau_U} \Delta L(t) dt.$$

By linearity of integration,

$$\Delta IBR = \Delta \mathrm{IM} + \Delta ID + \Delta IL.$$

The same identity holds for any common nonnegative time-weighting function $w(t)$ with $\int_{\tau_L}^{\tau_U} w(t) \, dt = 1$, by linearity (Corollary A1).

Integrated components are time-weighted averages of their horizon-specific counterparts. They are not moments obtained by pooling predictions across horizons; in particular, integrated dispersion averages cross-sectional prediction-variance differences, and integrated alignment averages horizon-specific covariance contributions. The full-data decompositions above are algebraic and do not themselves require censoring assumptions. The assumptions summarized in Section 2.1.2 are required when the corresponding moments are recovered from right-censored observations.

### 2.3.2 Hájek-normalized IPCW empirical measure and time-specific estimation

The same estimated censoring distribution and subject-specific weights must be used for both prediction rules in each pairwise comparison. We define the common Hájek-normalized IPCW empirical operator by

$$\hat{\mathbb{E}}_t^W(h) = \frac{\sum_{i=1}^n \hat{W}_i(t) h_i}{\sum_{i=1}^n \hat{W}_i(t)}.$$

Provided that $\sum_{i=1}^n \hat{W}_i(t) > 0$, this operator defines a discrete weighted probability measure over the observed sample at horizon $t$. For variables $H$ and $Q$, define the corresponding weighted variance and covariance as

$$\widehat{\mathrm{Var}}_t^W(H) = \hat{\mathbb{E}}_t^W(H^2) - \left\{\hat{\mathbb{E}}_t^W(H)\right\}^2$$

and

$$\widehat{\mathrm{Cov}}_t^W(H, Q) = \hat{\mathbb{E}}_t^W(HQ) - \hat{\mathbb{E}}_t^W(H)\hat{\mathbb{E}}_t^W(Q).$$

The normalization by the sum of IPCW weights has previously been used for the Brier score itself (Prince et al., equation 5).[8] Here it also defines a common empirical probability measure for the first moments, second moments, and cross-moments required for the decomposition.

Prediction moments are observed for every participant. We weight them with the outcome moments so that the total equals the difference between the two Hájek-normalized IPCW Brier scores and the alignment contribution is an ordinary covariance under that same measure. With same-sample marginal Kaplan–Meier weights under the conditions stated below, this total also equals the conventional Graf-type IPCW Brier-score difference, so the decomposition explains the reported overall contrast.

An exactly additive hybrid using unweighted prediction moments generally gives a different finite-sample total (Remark A1). Both totals consistently estimate the same population Brier-risk contrast under the conditions of Proposition A2. The choice is therefore one of finite-sample definition and interpretation, not consistency under valid censoring adjustment. Under censoring-model misspecification, the totals can have different probability limits; the common-measure dispersion contrast then may inherit bias from the censoring weights (Section 3.3).

The conventional Horvitz–Thompson (HT) total equals the normalized total times $\overline{W}(t) = n^{-1}\sum_i \hat{W}_i(t)$ (Proposition A1). With same-sample marginal Kaplan–Meier weights, positive censoring survival, no active weight truncation and no shared event/censoring times, $\overline{W}(t) = 1$ exactly.[12] This applies to the continuous-time marginal-KM simulations, even under misspecification. Shared event/censoring times with the implemented risk-set convention, or conditional Cox weights, can yield nonunit mass. Event-first risk-set handling can restore the corresponding Kaplan–Meier weighting identity when event and censoring times coincide; shared times alone do not imply nonunit mass.[12]

For prediction rule k, define the Hájek-normalized IPCW estimator of the time-specific Brier risk as

$$\hat{R}_k(t) = \hat{\mathbb{E}}_t^W\left[\left\{Y_t^{\mathrm{obs}} - p_k(t, X)\right\}^2\right].$$

The estimated pairwise Brier-risk contrast is $\widehat{\Delta R}(t) = \hat{R}_1(t) - \hat{R}_0(t)$. Define the weighted marginal event probability and weighted mean prediction as $\hat{\mu}_Y(t) = \hat{\mathbb{E}}_t^W\left(Y_t^{\mathrm{obs}}\right)$ and $\hat{\mu}_k(t) = \hat{\mathbb{E}}_t^W\{p_k(t, X)\}, k \in \{0, 1\}$.

The mean-bias contrast is estimated by

$$\widehat{\Delta M}(t) = \left[\hat{\mu}_1(t) - \hat{\mu}_Y(t)\right]^2 - \left[\hat{\mu}_0(t) - \hat{\mu}_Y(t)\right]^2.$$

The dispersion contrast is estimated by

$$\widehat{\Delta D}(t) = \widehat{\mathrm{Var}}_t^W\{p_1(t, X)\} - \widehat{\mathrm{Var}}_t^W\{p_0(t, X)\}.$$

Using the observable representation derived in Section 2.2.3, the alignment contrast is estimated by

$$\widehat{\Delta L}(t) = -2\widehat{\mathrm{Cov}}_t^W\left[Y_t^{\mathrm{obs}}, p_1(t, X) - p_0(t, X)\right].$$

Because the total contrast and all three component contrasts are calculated under the same normalized weighted empirical operator,

$$\widehat{\Delta R}(t) = \widehat{\Delta M}(t) + \widehat{\Delta D}(t) + \widehat{\Delta L}(t)$$

holds exactly in every observed sample, up to floating-point rounding error. Exact empirical additivity is algebraic and does not require a correctly specified censoring model; valid recovery of the full-data population contrasts does.

### 2.3.3 Evaluation interval, time grid, and integrated estimation

The evaluation interval $[\tau_L, \tau_U]$ and the time grid should be prespecified without reference to the observed performance differences between the candidate prediction rules. The upper limit $\tau_U$ should be restricted to a period with adequate follow-up and censoring survival probabilities bounded sufficiently away from zero. This restriction limits instability arising from large inverse censoring weights near the end of follow-up. Weight diagnostics, including the maximum weight and effective sample size, should be examined across the selected evaluation interval. The same evaluation interval, time grid, numerical integration rule, and censoring-adjustment procedure must be used for both prediction rules in a pairwise comparison.

The lower limit $\tau_L$ may be zero or a clinically meaningful positive prediction horizon. A positive lower limit may be appropriate when few events occur early in follow-up, when predictions are unstable at very early horizons, or when the prediction rules are not defined at time zero.

For a prespecified grid $\mathcal{T} = \{\tau_L = t_1 < \cdots < t_J = \tau_U\}$, let $H = \tau_U - \tau_L$. Define the normalized trapezoidal operator

$$\mathcal{A}_{\mathcal{T}}(f) = \frac{1}{H} \sum_{j=1}^{J-1} \frac{t_{j+1} - t_j}{2} \{f(t_j) + f(t_{j+1})\}.$$

The population targets for all reported integrated analyses are

$$\Delta \mathrm{IBR}_{\mathcal{T}} = \mathcal{A}_{\mathcal{T}}(\Delta R), \quad \Delta \mathrm{IM}_{\mathcal{T}} = \mathcal{A}_{\mathcal{T}}(\Delta M),$$

$$\Delta \mathrm{ID}_{\mathcal{T}} = \mathcal{A}_{\mathcal{T}}(\Delta D)$$

and

$$\Delta \mathrm{IL}_{\mathcal{T}} = \mathcal{A}_{\mathcal{T}}(\Delta L).$$

We estimate each target by applying the same operator to its estimated horizon-specific curve. For example,

$$\widehat{\Delta \mathrm{IBR}}_{\mathcal{T}} = \mathcal{A}_{\mathcal{T}}\left(\widehat{\Delta R}\right).$$

The numerical analyses use 41 horizons from 1 to 5 years in 0.1-year steps. We suppress the grid subscript in the results and tables.

Because the pointwise identity holds at every grid point and the trapezoidal rule is applied identically to all four curves as a linear operator,

$$\widehat{\Delta IBR} = \widehat{\Delta \mathrm{IM}} + \widehat{\Delta ID} + \widehat{\Delta IL}$$

also holds exactly, up to floating-point rounding error. This identity concerns the fixed-grid quantities. The continuous-time integrals in Section 2.3.1 may differ by quadrature error.

Because normalization is performed separately at each horizon, integrated components average quantities on a common unit-mass scale; their temporal contribution is therefore governed by the prespecified time weighting rather than by variation in empirical IPCW mass.

### 2.3.4 Consistency and scope for estimated prediction rules

Consistency extends standard IPCW identification of expected Brier risk to the weighted moments defining the component contrasts.[3] Under consistent censoring estimation, the empirical IPCW mass converges to one, so Hájek normalization preserves the population target.

For each fixed prediction horizon, the following conditions suffice:

1. independent and identically distributed observations;
2. conditional independent censoring, $T \perp C|Z$;
3. positivity $\inf_{u\in[0,\tau_U],\, z\in\mathcal{Z}} G(u|z) \geq \epsilon > 0$;
4. uniform consistency $a_n = \sup_{u\in[0,\tau_U],\, z\in\mathcal{Z}} \left|\hat{G}(u|z) - G(u|z)\right| \xrightarrow{p} 0$, where $\mathcal{Z}$ is the relevant covariate support;
5. bounded prediction rules $p_1(t, X), p_0(t, X) \in [0, 1]$; and
6. prediction rules that are fixed or estimated using a training sample independent of the evaluation sample.

Under these conditions, the proposed time-specific estimators are consistent for their corresponding full-data population contrasts. Specifically, for each fixed $t$,

$$\widehat{\Delta R}(t) \xrightarrow{p} \Delta R(t),$$

$$\widehat{\Delta M}(t) \xrightarrow{p} \Delta M(t), \widehat{\Delta D}(t) \xrightarrow{p} \Delta D(t),$$

and

$$\widehat{\Delta L}(t) \xrightarrow{p} \Delta L(t).$$

The formal conditions and proof are provided in Proposition A2.

For a fixed finite grid $\mathcal{T}$, pointwise consistency at its nodes and continuity of the finite weighted sum imply

$$\widehat{\Delta \mathrm{IBR}}_{\mathcal{T}} \xrightarrow{p} \Delta \mathrm{IBR}_{\mathcal{T}},$$

$$\widehat{\Delta \mathrm{IM}}_{\mathcal{T}} \xrightarrow{p} \Delta \mathrm{IM}_{\mathcal{T}},$$

$$\widehat{\Delta \mathrm{ID}}_{\mathcal{T}} \xrightarrow{p} \Delta \mathrm{ID}_{\mathcal{T}},$$

and

$$\widehat{\Delta \mathrm{IL}}_{\mathcal{T}} \xrightarrow{p} \Delta \mathrm{IL}_{\mathcal{T}}.$$

These limits refer to the population trapezoidal targets. With a fixed grid, increasing the sample size does not remove quadrature error relative to a continuous-time integral. Corollary A2 gives the fixed-grid argument.

The consistency result applies directly to fixed prediction rules or to rules trained in a sample independent of the evaluation sample. When prediction rules are estimated and assessed using cross-fitting, out-of-sample prediction can reduce optimistic performance bias, but formal asymptotic validity for general data-adaptive learners requires additional conditions on convergence, stability, and complexity; such theory is beyond the scope of the present study. Overlapping training sets also induce dependence among cross-validation errors and complicate the target and uncertainty of predictive-performance estimates.[13,14]

Consistency and the exact empirical identity concern different properties. The identity holds algebraically under any common nonnegative weights with a positive total weight, whereas consistency for the full-data population contrasts requires valid censoring adjustment.

### 2.3.5 Limiting biases under censoring-model misspecification

Under the conditions of Proposition A2 except correct censoring-model specification, suppose the estimated censoring survival converges uniformly to a positive limit $G^*$ bounded away from zero. At a fixed horizon $t$, define the censoring tilt $a_t(T,Z)$ as $G(T- \mid Z)/G^*(T- \mid Z)$ for $T \leq t$ and $G(t \mid Z)/G^*(t \mid Z)$ for $T > t$. For each bounded full-data moment $h$ needed in the decomposition, the normalized IPCW estimator converges to $Q_t(h) = E(a_t h)/E(a_t)$. Its limiting distortion is

$$\delta(h) = Q(h) - E(h) = Cov(a,h)/E(a).$$

Here and below the horizon index is suppressed. Write $Y = Y_t$ and $p_k = p_k(t,X)$, and define the full-data prediction means, event probability, prediction difference, signed mean errors and their distortions by

$$\mu_k = E(p_k), \; \pi = E(Y), \; q = p_1 - p_0,$$

$$e_k = \mu_k - \pi, \; v_k = \delta(p_k), \; u_k = v_k - \delta(Y).$$

Define the limiting biases of the three component estimators as the differences between their probability limits and the intended full-data contrasts. Corollary A3 gives their exact values:

$$b_M = 2e_1u_1 + {u_1}^2 - 2e_0u_0 - {u_0}^2,$$

$$b_D = \delta({p_1}^2 - {p_0}^2) - 2\mu_1v_1 + 2\mu_0v_0 - {v_1}^2 + {v_0}^2,$$

$$b_L = -2\{\delta(Yq) - \pi\delta(q) - E(q)\delta(Y) - \delta(Y)\delta(q)\}.$$

The total limiting bias has the direct representation

$$b_R = \delta(p_1^2 - p_0^2 - 2Yq) = b_M + b_D + b_L.$$

Thus, misspecified censoring adjustment can distort prediction-only moments as well as outcome-dependent moments. The total limiting bias is zero if and only if the censoring tilt is uncorrelated with the paired squared-error difference; individual component biases may nevertheless be nonzero. Common fixed-grid integration preserves this bias identity and allows cancellation across horizons. These are differences between probability limits and population targets, not finite-sample bias formulas. Proposition A3 and Corollary A3 in Appendix A provide the derivation.

### 2.3.6 Statistical inference

Because the estimators are nonlinear functions of weighted moments and may depend on estimated censoring distributions and prediction rules, we use subject-level nonparametric bootstrap inference.

For fixed-rule inference, subjects are resampled with their observed follow-up, covariates, and predictions; the censoring distribution and all contrasts are re-estimated in each bootstrap sample. If model-development uncertainty is part of the inferential target, the entire development and evaluation procedure, including preprocessing, tuning, fold construction, and out-of-fold prediction, would need to be accounted for, for example through resampling of the entire procedure; such resampling alone does not establish validity for general cross-fitted learning procedures.[13,14]

For each fixed prediction horizon $t$, pointwise confidence intervals may be constructed from the bootstrap distributions of

$$\widehat{\Delta R}(t),\ \widehat{\Delta M}(t),\ \widehat{\Delta D}(t),\ \widehat{\Delta L}(t).$$

Confidence intervals for the integrated contrasts

$$\Delta\widehat{IBR},\ \Delta\widehat{\mathrm{IM}},\ \Delta\widehat{ID},\ \Delta\widehat{IL}$$

may be obtained analogously.

Intervals at individual horizons are pointwise. With signed mean errors $e_k(t) = E\{p_k(t,X)\} - E(Y_t)$, the gradient of $\Delta M = e_1^2 - e_0^2$ is $(2e_1, -2e_0)$. When both errors are zero the first derivative vanishes. Near this case, percentile-bootstrap and normal intervals for $\Delta M(t)$ can be unreliable, as can intervals for the integrated contrast when this occurs across the grid.[7,15]

# 3. Simulation study

## 3.1 Design and data-generating mechanisms

The aims were to assess recovery of the total and component contrasts, finite-sample variability and exact additivity, confidence-interval performance, and the behavior of misspecification bias as sample size increased.

Baseline covariates were generated independently, with the first covariate sampled from a standard normal distribution truncated to $[-3,3]$:

$$X_1 \sim \mathrm{TN}\left(0,1;[-3,3]\right), X_2 \sim \mathrm{Bernoulli}(0.5), X_3 \sim \mathrm{Uniform}(-1,1).$$

Event times followed a Weibull proportional-hazards model with conditional survival function

$$P(T > t|X) = \exp\left[-0.075t^{1.35}\exp\left\{\eta(X)\right\}\right],$$

where

$$\eta(X) = 0.55X_1 - 0.45X_2 + 0.60\sin(X_1) + 0.50X_1X_2 + 0.35X_3^2.$$

The corresponding true cumulative event risk was

$$r_t(X) = 1 - \exp\left[-0.075t^{1.35}\exp\left\{\eta(X)\right\}\right].$$

Event times were generated by inverse-transform sampling.

### Prediction scenarios.

Two fixed rules were compared. Rule 0 was the oracle rule; rule 1 was perturbed to create three distinct error structures. Contrasts were defined as rule 1 minus rule 0, so positive total contrasts favored the oracle rule.

$$p_0(t, X) = r_t(X)$$

$$\Delta R(t) = R_1(t) - R_0(t),$$

### Mean-shift scenario

In the mean-shift scenario,

$$p_0(t, X) = r_t(X),$$

whereas

$$p_1(t, X) = \mathrm{expit}\left[\mathrm{logit}\left\{r_t(X)\right\} + 0.55\right].$$

This perturbation produced systematic overprediction, primarily affecting mean bias.

### Underdispersion scenario

In the underdispersion scenario,

$$p_0(t, X) = r_t(X),$$

whereas

$$p_1(t, X) = \operatorname{expit}\left[0.60\operatorname{logit}\left\{r_t(X)\right\}\right].$$

This transformation compressed predicted log-odds toward zero, producing opposing dispersion and alignment contributions.

### Nonlinear-misspecification scenario

In the nonlinear-misspecification scenario,

$$p_0(t, X) = r_t(X),$$

whereas

$$p_1(t, X) = 1 - \exp\left[-0.075t^{1.35}\exp\{0.55X_1 - 0.45X_2\}\right].$$

Rule 1 therefore omitted nonlinear and interaction terms from the true risk function.

### Near-null scenario for interval evaluation.

An additional near-null rule was used only for confidence-interval evaluation at $n=300$ and $n=1,000$:

$$p_0(t, X) = r_t(X),$$

$$p_1(t, X) = \operatorname{expit}\left[\operatorname{logit}\left\{r_t(X)\right\} + 0.05\right].$$

This yielded small nonzero contrasts; an exact-null comparison was avoided because identical rules would produce identically zero empirical contrasts under the common weighted measure. This near-null setting does not evaluate first-order degeneracy of the mean-bias contrast when both rules are calibrated in the large but differ in their individual predictions. A separate exact first-order degeneracy diagnostic compared the oracle rule with a constant-risk rule equal to the population marginal event probability at each horizon. Both rules thus had zero signed mean error, although their individual predictions differed.

### Censoring mechanisms.

Censoring times followed an exponential proportional-hazards model; the censoring linear predictor was zero under independent censoring and covariate-dependent otherwise:

$$\eta_C(X) = 0.75X_1 - 0.55X_2 + 0.35X_3.$$

The baseline rate was calibrated to approximately 20% or 40% censoring.

The main study used $n=300$ and $n=1,000$. A stress analysis used $n=100$, 300, 1,000, and 3,000 under approximately 40% covariate-dependent censoring to examine persistent misspecification bias as sampling variability decreased.

## 3.2 Estimands, estimation, and performance measures

The simulation tables report $\Delta R(t)$, $\Delta M(t)$, $\Delta D(t)$, and $\Delta L(t)$ at 3 years and their integrated counterparts over 1–5 years. Integrated quantities used uniform weighting on a prespecified 0.1-year grid with trapezoidal integration.

All contrasts were estimated with the Hájek-normalized IPCW empirical measure. The censoring distribution was estimated by marginal Kaplan–Meier or by a conditional Cox model containing X1, X2, and X3. Marginal Kaplan–Meier was valid under independent censoring and deliberately misspecified under covariate-dependent censoring; the conditional Cox model was correctly specified for the simulated dependent-censoring mechanism.[3]

Population reference contrasts for the point-estimation, sample-size stress, and interval-performance analyses were calculated by deterministic Gauss–Legendre quadrature over the two continuous covariates and exact summation over the binary covariate. We used 128 nodes per continuous dimension and verified numerical agreement with 64 nodes; both time-specific and integrated reference contrasts used the prespecified time grid. Stress-analysis bias and RMSE were recalculated from the archived replicate means and empirical standard deviations using these common reference contrasts.

The main point-estimation study and sample-size stress analysis each used 1,000 Monte Carlo datasets per setting. The stress analysis applied the deliberately misspecified marginal Kaplan–Meier adjustment under 40% covariate-dependent censoring.

Interval performance was examined under independent censoring with marginal Kaplan–Meier, dependent censoring with correctly specified conditional Cox adjustment, and dependent censoring with misspecified marginal Kaplan–Meier. Each combination of censoring adjustment and sample size used 500 outer datasets and 300 subject-level bootstrap samples. The four prediction scenarios shared each dataset, resampling indices and estimated censoring weights; prediction rules remained fixed. The censoring model was re-estimated in each bootstrap sample. Estimator warnings, errors, nonfinite estimates or invalid weight support were treated as failures. An interval was constructed only when the point estimate and all 300 bootstrap estimates succeeded. Failed outer datasets were retained, not replaced.

Two-sided 95% percentile and bootstrap-standard-error normal intervals were evaluated. For the separate exact-degeneracy diagnostic, we used 500 datasets of size 300 with approximately 20% independent censoring and 300 bootstrap samples per dataset, the same 41-point grid, and marginal Kaplan–Meier adjustment. Population marginal risks and reference contrasts were calculated by deterministic quadrature. This separate R diagnostic was not included in the four-scenario aggregate interval summaries.

Performance was summarized by bias, empirical standard deviation, and RMSE. The stress analysis additionally reported |Bias|/SD and the Monte Carlo standard error of bias, estimated as empirical $SD/\sqrt{M}$.

Numerical preservation of the decomposition was assessed by the residual

$$e_{\mathrm{id}}(t) = \widehat{\Delta R}(t) - \{\widehat{\Delta M}(t) + \widehat{\Delta D}(t) + \widehat{\Delta L}(t)\}.$$

with the integrated residual defined analogously; we recorded the maximum absolute residual across replicates and evaluated horizons.

Interval performance was summarized by interval availability, empirical coverage conditional on availability, the joint proportion of available intervals covering the truth, and mean width among available intervals. For a single estimand and scenario, 500 outer replicates yield a Monte Carlo standard error (MCSE) of approximately 0.010 at 95% coverage. For Table 3, MCSEs were computed as the empirical SD of the within-dataset mean coverage indicators across four scenarios and eight estimands, divided by the square root of 500 (all intervals were available). This accounts for dependence among scenarios and estimands within a dataset. Maximum IPCW weight, minimum contributing censoring survival and minimum effective sample size (ESS) were recorded over all evaluation horizons and original and bootstrap samples.[16]

## 3.3 Results

The three prediction scenarios generated distinct component structures (Table 1): mean shift was driven mainly by mean bias, whereas underdispersion and nonlinear misspecification involved substantial cancellation between dispersion and alignment.

Under independent censoring with marginal Kaplan–Meier and under dependent censoring with correctly specified conditional Cox adjustment, bias was small and empirical variability decreased with increasing sample size (Table 2).

Misspecified marginal Kaplan–Meier adjustment under covariate-dependent censoring produced persistent component bias. Dispersion depends only on the distribution of baseline predictions and can be estimated from all participants without censoring weights. Under the common measure, misspecified weights distort that distribution and introduce bias into dispersion. Using unweighted prediction variances removes this source of bias from dispersion but does not repair the outcome-dependent moments or guarantee a less biased total.

In the sample-size stress analysis, absolute bias did not increase systematically, but several component biases persisted while empirical SD decreased. Consequently, |Bias|/SD increased markedly; for integrated dispersion it rose from 0.88 to 5.23 for mean shift, 0.87 to 4.48 for underdispersion, and 0.49 to 2.41 for nonlinear misspecification as n increased from 100 to 3,000 (Supplementary Table S1). Component biases could also cancel in the total contrast. In nonlinear misspecification at $n=3{,}000$, $\Delta IBR$ bias was 0.00023 despite biases of −0.00140, 0.00291, and −0.00128 in $\Delta IM$, $\Delta ID$, and $\Delta IL$, respectively. The decomposition identity held to floating-point precision in every setting, including under censoring-model misspecification.

Under correct censoring adjustment, coverage averaged across four scenarios and eight estimands ranged from 0.936 to 0.943 for percentile intervals and from 0.940 to 0.949 for normal intervals (Table 3; Figure 1; Supplementary Table S2). All 3,000 outer datasets and 900,000 bootstrap estimates completed without recorded estimator warnings or failures; availability was 100% and conditional and joint coverage coincided. The MCSEs of average coverage ranged from 0.0042 to 0.0069 across settings and interval methods.

With misspecified marginal adjustment, average percentile coverage decreased from 0.864 at $n=300$ to 0.710 at $n=1{,}000$, with corresponding normal coverages of 0.867 and 0.718; interval widths decreased with increasing sample size (Figure 2; Supplementary Table S3). For integrated dispersion, percentile-bootstrap coverage fell from 0.660 to 0.174 in the mean-shift scenario and from 0.678 to 0.234 in the underdispersion scenario (Supplementary Table S2).

Within each censoring setting, percentile and normal intervals had similar empirical coverage and average width.

In the exact-degeneracy diagnostic, percentile and normal interval coverage for the mean-bias contrast was 99.2% and 100.0%, respectively, both at 3 years and for the integrated contrast. Coverage for the other contrasts ranged from 92.4% to 95.4% (Supplementary Table S7). The maximum absolute decomposition residual was $1.67 \times 10^{-16}$. These findings illustrate nonnominal coverage in this setting, not general conservativeness or validity at degeneracy.

In the interval study, the minimum contributing censoring survival was 0.00291, the maximum IPCW weight was 343.27, and the minimum ESS was 3.86. Under conditional Cox adjustment at $n=300$, 9 of 500 outer datasets had ESS below 10 in at least one original or bootstrap evaluation. No weight truncation was introduced.

# 4. Illustrative empirical analysis

## 4.1 Data and prediction models

We illustrated the decomposition using the Mayo Clinic primary biliary cholangitis dataset distributed with the survival package in R (survival::pbc; see the data and code availability statement).[17] The endpoint was death or liver transplantation, with other observations right censored at last follow-up. The common predictor set comprised age, sex, edema status, serum bilirubin, serum albumin, and prothrombin time; bilirubin and prothrombin time were log-transformed. Complete-case analysis yielded 416 participants, including 185 events, with median observed follow-up of 4.74 years (Table 4).

We compared two Cox prediction rules and a random survival forest (RSF) prediction rule.[18] The Cox models used the common predictor set, with linear terms or natural cubic splines (3 degrees of freedom) for continuous predictors and categorical sex and edema. The rules were selected to illustrate differences in prediction structure, not to identify an optimal clinical model.

## 4.2 Out-of-sample evaluation and censoring adjustment

Model comparisons used out-of-fold predictions from the same five-fold partition. The linear and spline Cox predictions were regenerated within these folds; the RSF predictions were obtained from the saved prediction archive. All 416 evaluation records were uniquely matched across the three prediction rules (Supplementary note: PBC implementation and diagnostics).

Time-specific contrasts were evaluated from 1 to 5 years in 0.1-year increments and integrated using the trapezoidal rule.

The primary analysis used same-sample marginal Kaplan–Meier weights shared across prediction rules.[8] We assumed $C \perp (T, X)$ for recovery of outcome–prediction moments. This is a substantive assumption about follow-up.

We examined three exploratory alternatives to marginal Kaplan–Meier adjustment: conditional Cox adjustment using the baseline predictors, stratified Kaplan–Meier using albumin and log-transformed prothrombin time, and an additive-hazard estimator using the same two variables with a monotonicity repair. Gerds and Schumacher reported covariate-dependent censoring and possible time-varying effects of albumin and prothrombin time in a related PBC dataset.[3] Their dataset and evaluation procedures were not identical to ours, but this finding motivates caution in interpreting the marginal analysis. Details of these sensitivity analyses are provided in the Supplementary note: PBC implementation and diagnostics.

Pairwise contrasts were defined as the first named model minus the second named model; a positive total contrast therefore favored the second model. Component contrasts used the same orientation.

At each horizon, we recorded the number at risk, IPCW weight sum, maximum weight, effective sample size

$$ESS(t) = \frac{\left\{\sum_{i=1}^{n} \hat{W}_i(t)\right\}^2}{\sum_{i=1}^{n} \hat{W}_i(t)^2}.$$

and the maximum absolute decomposition-identity error across pairwise comparisons.

Inference conditioned on the realized out-of-fold predictions. In 1,000 subject-level bootstrap samples, participants and fixed predictions were resampled jointly, the censoring distribution was re-estimated, and all contrasts were recalculated. These percentile intervals reflect evaluation-sample and censoring-estimation uncertainty, but not model-development, tuning, or fold-selection uncertainty. They are working intervals, not established nominal confidence intervals for either the full cross-fitted learning procedure or a formal conditional sampling distribution given all realized predictions. The dependence induced by overlapping training folds is a reason not to interpret these intervals as nominal cross-validation confidence intervals.[13,14]

## 4.3 Empirical decomposition and diagnostics

Table 5 shows the pairwise integrated contrasts. For linear Cox versus spline Cox, $\Delta\mathrm{IBR}$ was $-0.0015$, with $\Delta\mathrm{ID}=-0.0044$ and $\Delta\mathrm{IL}=0.0029$. For linear Cox versus archived RSF, $\Delta\mathrm{IBR}$ was $-0.0016$, with $\Delta\mathrm{ID}=0.0025$ and $\Delta\mathrm{IL}=-0.0040$. For spline Cox versus archived RSF, $\Delta\mathrm{IBR}$ was $-0.0001$, with $\Delta\mathrm{ID}=0.0069$ and $\Delta\mathrm{IL}=-0.0069$. All three $\Delta\mathrm{IM}$ estimates rounded to zero at four decimals.

Evaluation-conditional 95% working intervals for all three integrated total contrasts included zero. The time-specific trajectories showed changes in the relative dispersion and alignment contributions over follow-up (Figure 3; Supplementary Table S4).

Over the 41 horizons, signed mean errors ranged from $-0.0081$ to 0.0034 for linear Cox, $-0.0047$ to 0.0060 for spline Cox, and 0.0000 to 0.0106 for archived RSF. They were small relative to fixed-prediction bootstrap standard errors (Supplementary Table S5 note), warranting caution about near-degeneracy without establishing exact calibration.

The empirical identity held to floating-point precision at every horizon. The normalized and HT scales were nearly identical in this application, with weight sums close to the sample size of 416. The maximum weight at 5 years was 1.41 and the effective sample size was 320.5 (Supplementary Table S5 and Supplementary note: PBC implementation and diagnostics).

The exploratory conditional Cox censoring model produced point estimates close to those from the primary marginal Kaplan–Meier analysis. All 1,000 bootstrap fits completed, but 348 (34.8%) produced warnings about potentially infinite coefficients (Supplementary Table S6). These results are reported as diagnostic sensitivity summaries, not evidence that the marginal censoring assumption was satisfied.

In the additional two-covariate sensitivity analysis, the integrated spline Cox minus RSF total contrast ranged from −0.000069 to 0.000091 across marginal Kaplan–Meier, stratified Kaplan–Meier and the monotone-repaired additive-hazard adjustment, while dispersion ranged from 0.006872 to 0.007004 and alignment from −0.006904 to −0.006862. All 3,000 fits completed, with maximum weights below 4.35 and minimum effective sample sizes above 268 across bootstrap samples and horizons. The additive-hazard adjustment required monotonicity repair in every bootstrap sample (median maximum absolute cumulative-hazard correction 0.467). These results are exploratory; the additive-hazard estimates are not unmodified Aalen estimates (Supplementary Table S8).

## 5. Discussion

The pairwise UDAM decomposition for binary outcomes[7] retains its squared-error identity at each survival prediction horizon. The components are diagnostic contributions, not independent performance criteria.[19] Greater dispersion is neither inherently favorable nor unfavorable, and alignment is a covariance contribution rather than a stand-alone discrimination measure. Mean bias reflects only calibration-in-the-large: a zero contrast indicates equal squared mean errors, not necessarily mean calibration of either rule.

If both rules are moderately calibrated, their prediction–outcome covariances equal their prediction variances, the alignment contrast equals minus twice the dispersion contrast, and the total risk contrast equals minus the dispersion contrast.[20] When the event probability lies strictly between zero and one, the alignment contrast equals minus twice the product of that probability, its complement, and the difference in signed discrimination slopes (the integrated discrimination improvement at that horizon).[21] The decomposition complements rather than replaces conventional calibration, discrimination, and clinical utility assessment.

The survival extension recovers outcome-dependent moments under right censoring and averages horizon-specific contrasts over time. Predictions themselves are observed for all baseline records. A near-zero integrated mean-bias contrast can arise from similar squared mean errors at each horizon, from cancellation of positive and negative contrasts over time, or both.

The common Hájek measure yields the normalized IPCW Brier-score difference and an ordinary covariance interpretation for alignment. The hybrid using unweighted prediction moments is also consistent under valid censoring adjustment, but generally changes the finite-sample total and the interpretation of alignment. Its dispersion contrast is independent of the censoring model for fixed predictions; neither lower total bias under misspecification nor greater efficiency under correct specification is guaranteed. The HT total is recovered by multiplying by the empirical weight mass at each horizon before integration; this factor equals one under the same-sample marginal Kaplan–Meier conditions of Proposition A1.

Exact additivity is distinct from identification: it holds under any common nonnegative weights with positive total mass, whereas consistency requires valid censoring adjustment. Our formal consistency result concerns fixed or independently trained rules; it does not establish asymptotic validity for general cross-fitted learners or intervals that propagate their training uncertainty.

Simulations showed small bias and near-nominal average coverage under correct censoring adjustment, but extreme weights and low effective sample sizes occasionally occurred even under the correctly specified conditional Cox model. Under misspecified marginal adjustment with covariate-dependent censoring, persistent component bias became larger relative to sampling variability as sample size increased. Component biases could largely cancel in the total despite substantial undercoverage for individual contrasts. Earlier studies addressed misspecification for overall prediction error,[3,8-10] whereas Corollary A3 describes exact limiting bias propagation through squared mean errors, prediction variances, and prediction–outcome covariances. The simulations illustrate the corresponding finite-sample behavior.

In the PBC illustration, small integrated total contrasts arose alongside opposing dispersion and alignment point estimates; all total-contrast working intervals included zero. Their balance varied over follow-up. The primary marginal weighting had no marked weight instability at 5 years, whereas conditional Cox bootstrap fits were unstable. A related PBC analysis reported covariate-dependent censoring and possible time-varying effects,[3] so the marginal results require a substantive working assumption. Opposing component estimates persisted under the additional censoring adjustments, although the alignment intervals included zero and the additive-hazard adjustment required substantial monotonicity repair. These sensitivities do not establish conditional independent censoring. The illustration does not demonstrate clinical superiority or equivalence.

Several limitations remain. The partition is pair-specific rather than unique; model-specific dispersion and alignment retain latent-risk quantities requiring additional modeling. Finite-sample components depend on the empirical measure, evaluation interval, and time weighting.

The exact-degeneracy diagnostic showed overcoverage for the mean-bias contrast. When both signed mean errors vanish, the first derivative is zero; under a joint root-n Gaussian limit, the n-scaled contrast has a quadratic-form limit (Appendix A). Ordinary bootstrap approximations can fail at first-order degeneracy,[15] and this diagnostic does not establish general conservativeness or validity. The binary UDAM projection procedure[7] offers a possible starting point, but its censoring-adjusted joint moment estimation and coverage remain unestablished.

Future work could consider efficient hybrid or augmented estimators, inference for data-adaptive learners, simultaneous bands, and extensions to competing-risk outcomes.[22,23]

## 6. Conclusions

Under right censoring, a common normalized IPCW measure gives an exactly additive pairwise decomposition of time-specific and integrated Brier-risk contrasts. Correct estimation of the total does not ensure correct estimation of its components: valid population interpretation requires appropriate censoring adjustment. The framework complements conventional prediction assessment by revealing the contributions underlying overall Brier-risk differences.

## Software

Revised analyses and deterministic reference calculations used R 4.6.2; the revised interval study and PBC evaluation used survival 3.8-12 (and splines 4.6.2 for Cox refitting). The interval study used L'Ecuyer-CMRG random-number streams. The stress-study summaries were recalculated from archived aggregate results. Figures 1–2 were regenerated with ggplot2; Figure 3 and the separate exact-degeneracy diagnostic used base R. The Data Files contain available session records and analysis scripts.

## Use of generative artificial intelligence

During manuscript preparation in 2026, the authors used ChatGPT (OpenAI, exact model versions unavailable) to draft R code, revise the presentation of mathematical derivations, and edit the Methods, Results, and Supplementary Materials. In December 2026, ChatGPT also assisted with consistency checks. Reported estimates were checked against saved analysis outputs, and interval coverage and widths were recalculated from simulation records. The analyses used only simulated data and publicly available, de-identified data. The authors take responsibility for the methods, results, and interpretation.

## Ethics statement

The empirical analysis used publicly available, de-identified historical data distributed with the survival package. No new participant recruitment, contact, or access to identifiable information occurred. Ethical approval was not required because this methodological study used only simulated data and a publicly available, de-identified dataset.

## Data and code availability

The PBC dataset is publicly available in the survival R package (survival::pbc, https://cran.r-project.org/package=survival). The Data Files are separate from this preprint. The authors will deposit the R code, simulation results, out-of-fold predictions and README in a public repository upon journal publication. The README identifies analyses that rely on archived results.

## Funding

This work was supported by JSPS KAKENHI Grant Number 25K13392.

## Conflicts of interest

The authors declare no conflicts of interest.

**Author contributions**

Eiji Nakatani: Conceptualization, methodology, formal analysis, software, validation, visualization, writing – original draft, writing – review and editing, and funding acquisition. Hiroya Hashimoto: Methodology, validation, writing – review and editing.

# Figure legends

**Figure 1. Empirical coverage of percentile-bootstrap and normal-approximation confidence intervals**

Empirical coverage probabilities, evaluated against the deterministic reference contrasts, are shown for the integrated Brier-risk contrast and its mean-bias, dispersion, and alignment components, together with the corresponding time-specific contrasts at 3 years. Columns indicate prediction scenarios and rows indicate estimands. Circles denote normal-approximation intervals and triangles denote percentile-bootstrap intervals; the dashed horizontal line marks nominal 95% coverage. The vertical axis spans the full 0–1 range so that undercoverage from censoring-model misspecification remains visible. Each estimate is based on 500 outer Monte Carlo datasets and 300 bootstrap samples per dataset; all intervals were available. Prediction rules were fixed throughout this simulation. Within each column, IC–KM denotes independent censoring (20%) with marginal Kaplan–Meier adjustment, DC–Cox denotes covariate-dependent censoring (40%) with conditional Cox adjustment, and DC–KM denotes covariate-dependent censoring (40%) with marginal Kaplan–Meier adjustment. The numbers 300 and 1000 denote sample sizes.

**Figure 2. Average width of percentile-bootstrap and normal-approximation confidence intervals**

Average interval widths from the rerun interval study are shown for the integrated and 3-year time-specific Brier-risk and component contrasts. Columns indicate prediction scenarios and rows indicate estimands. Circles denote normal-approximation intervals and triangles denote percentile-bootstrap intervals. Widths generally decreased with increasing sample size and were similar for the two interval procedures. Prediction rules were fixed throughout this simulation. Vertical-axis scales differ across rows. Within each column, IC–KM denotes independent censoring (20%) with marginal Kaplan–Meier adjustment, DC–Cox denotes covariate-dependent censoring (40%) with conditional Cox adjustment, and DC–KM denotes covariate-dependent censoring (40%) with marginal Kaplan–Meier adjustment. The numbers 300 and 1000 denote sample sizes.

**Figure 3. Time-specific decomposition of pairwise Brier-risk contrasts in the PBC data.**

PBC, primary biliary cholangitis; Panel A compares linear Cox with spline Cox, Panel B compares linear Cox with random survival forest, and Panel C compares spline Cox with random survival forest. The solid line shows the estimated time-specific contrast and the shaded region the pointwise 95% percentile-bootstrap interval under the fixed-prediction approximation. Contrasts are the first named model minus the second named model, so positive $\Delta R(t)$ indicates lower Brier risk for the second named model; component signs do not by themselves indicate model superiority. In each bootstrap sample, individuals were resampled together with their fixed out-of-fold predictions and the censoring distribution was re-estimated. Because those predictions arose from overlapping training folds, the shaded regions are interpreted as evaluation-conditional working intervals rather than established nominal confidence bands for the full cross-fitted learning procedure. Numbers at risk and IPCW effective sample sizes are reported in Supplementary Table S5.

Figure 1

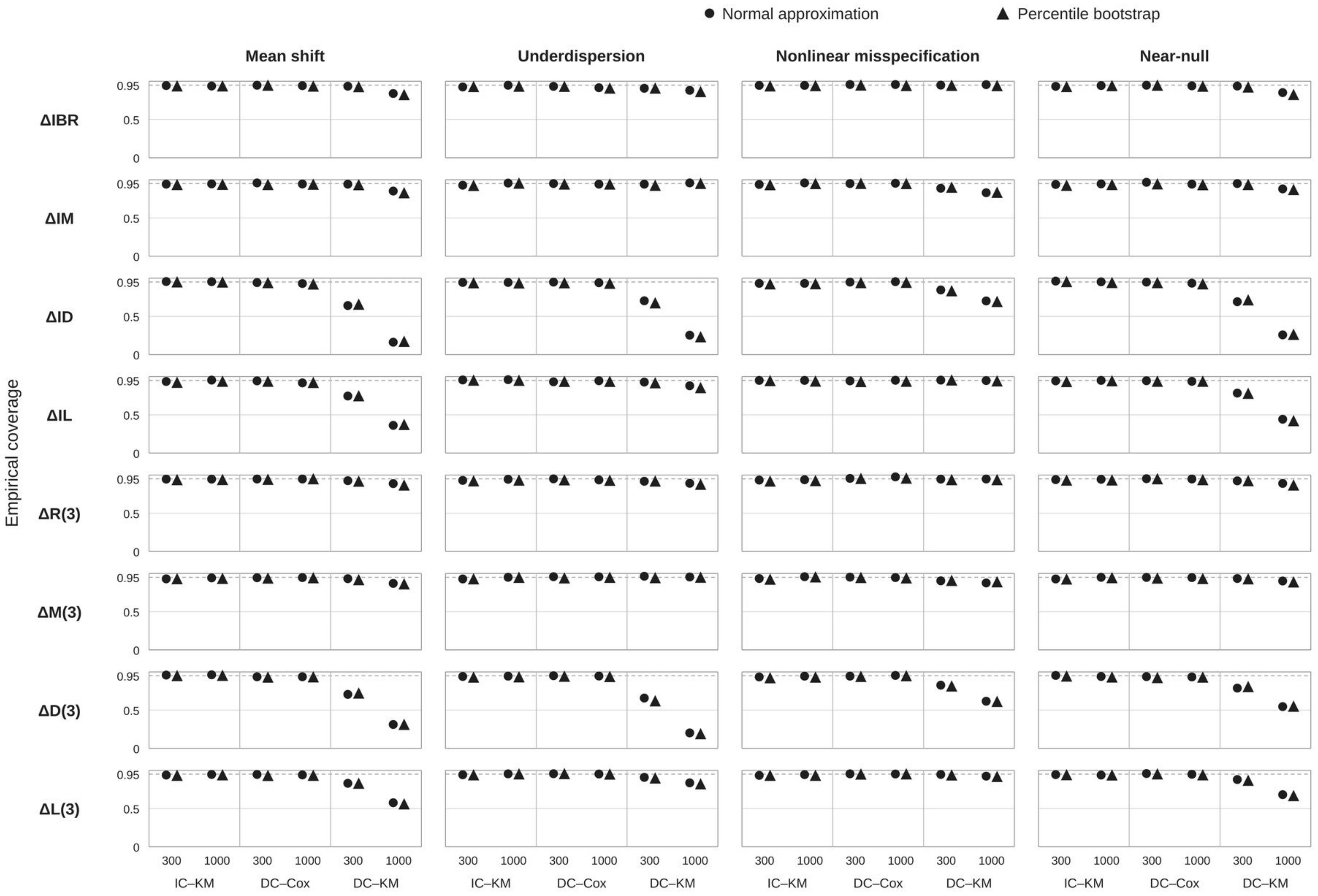

Normal approximation
Percentile bootstrap
Mean shift
Underdispersion
Nonlinear misspecification
Near-null
Empirical coverage
ΔIBR
ΔIM
ΔID
ΔIL
ΔR(3)
ΔM(3)
ΔD(3)
ΔL(3)
0.95
0.5
0
300 1000 300 1000 300 1000
IC–KM DC–Cox DC–KM

Figure 2

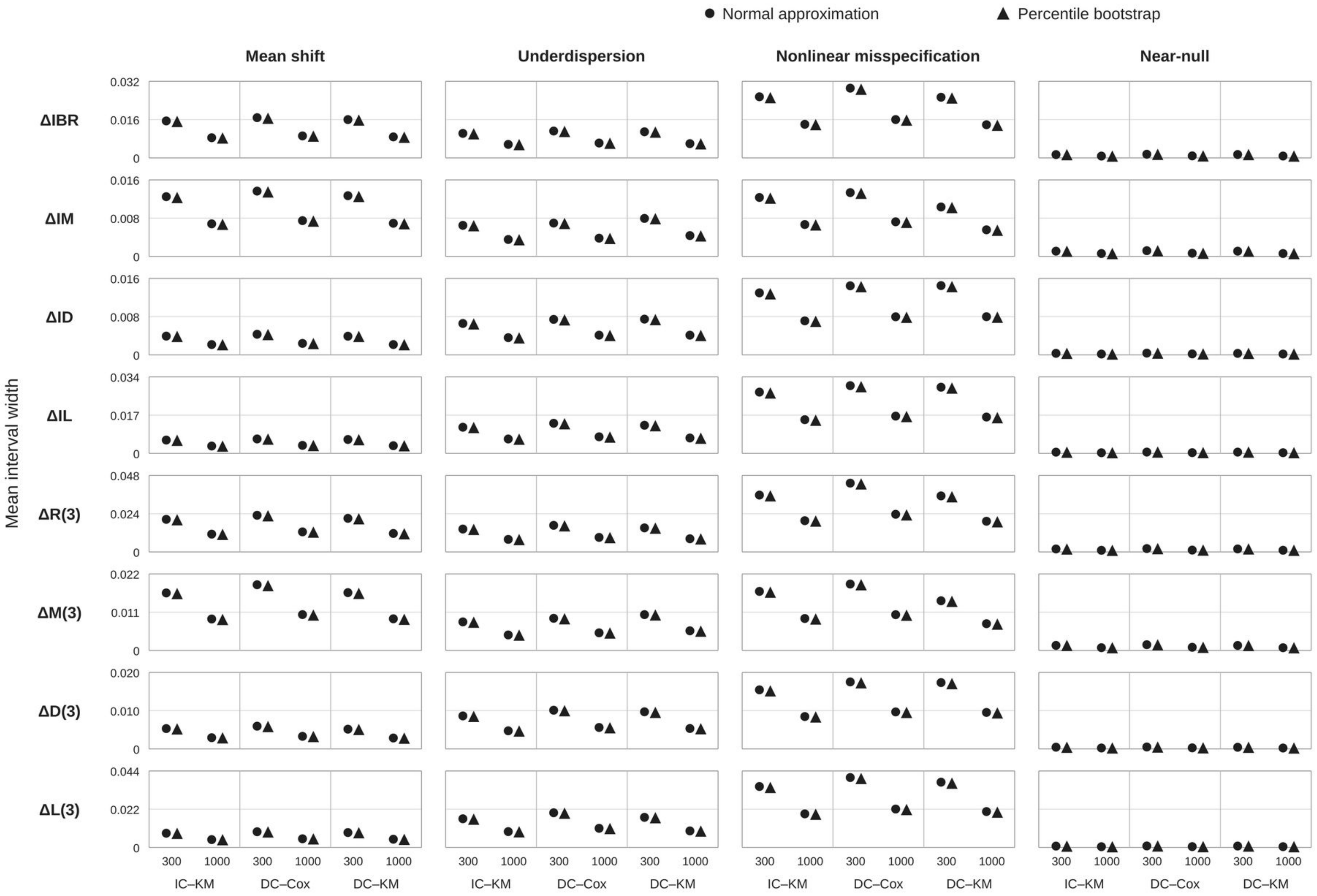

Normal approximation
Percentile bootstrap
Mean shift
Underdispersion
Nonlinear misspecification
Near-null
Mean interval width
ΔIBR
0.032
0.016
0
ΔIM
0.016
0.008
0
ΔID
0.016
0.008
0
ΔIL
0.034
0.017
0
ΔR(3)
0.048
0.024
0
ΔM(3)
0.022
0.011
0
ΔD(3)
0.020
0.010
0
ΔL(3)
0.044
0.022
0
300 1000 300 1000 300 1000
IC–KM DC–Cox DC–KM
300 1000 300 1000 300 1000
IC–KM DC–Cox DC–KM
300 1000 300 1000 300 1000
IC–KM DC–Cox DC–KM
300 1000 300 1000 300 1000
IC–KM DC–Cox DC–KM

Figure 3

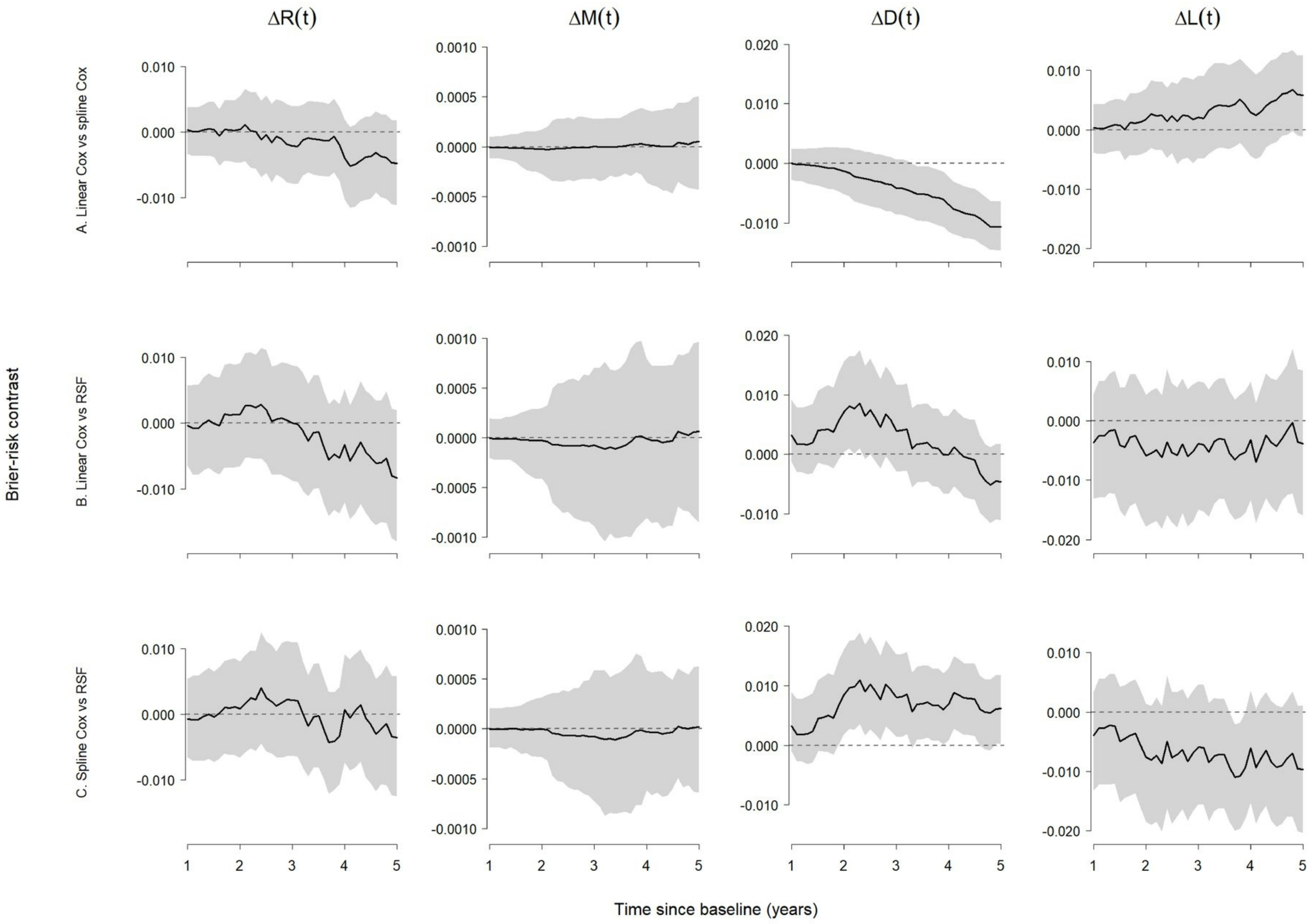

ΔR(t)
ΔM(t)
ΔD(t)
ΔL(t)
Brier-risk contrast
A. Linear Cox vs spline Cox
0.010
0.000
-0.010
0.0010
0.0005
0.0000
-0.0005
-0.0010
0.020
0.010
0.000
-0.010
0.010
0.000
-0.010
-0.020
B. Linear Cox vs RSF
0.010
0.000
-0.010
0.0010
0.0005
0.0000
-0.0005
-0.0010
0.020
0.010
0.000
-0.010
0.010
0.000
-0.010
-0.020
C. Spline Cox vs RSF
0.010
0.000
-0.010
0.0010
0.0005
0.0000
-0.0005
-0.0010
0.020
0.010
0.000
-0.010
0.010
0.000
-0.010
-0.020
1 2 3 4 5
1 2 3 4 5
1 2 3 4 5
1 2 3 4 5
Time since baseline (years)

**Table 1. Population values of the integrated Brier-risk contrasts under the three prediction scenarios.**

| Prediction scenario | $\Delta$IBR | $\Delta$IM | $\Delta$ID | $\Delta$IL |
| --- | --- | --- | --- | --- |
| Mean shift | 0.00878 | 0.00716 | 0.00519 | −0.00358 |
| Underdispersion | 0.00745 | 0.00266 | −0.02746 | 0.03225 |
| Nonlinear misspecification | 0.02721 | 0.00571 | −0.04728 | 0.06878 |

Population values were calculated by deterministic Gauss–Legendre quadrature over the continuous covariates and exact summation over the binary covariate. The bounded-support full-data distribution was used; X1 followed a standard normal distribution truncated to $[-3,3]$. Integrated contrasts were calculated over 1–5 years on a 0.1-year grid using the trapezoidal rule. The displayed values satisfy $\Delta\text{IBR} = \Delta\text{IM} + \Delta\text{ID} + \Delta\text{IL}$ up to numerical rounding.

**Table 2. Bias and root mean squared error of integrated Brier-risk contrast estimators in representative simulation settings.**

| Prediction scenario | Censoring setting | n | ΔIBR | ΔIM | ΔID | ΔIL |
|---|---|---|---|---|---|---|
| Mean shift | Independent 20%; KM | 300 | −0.00014 / 0.00401 | −0.00007 / 0.00325 | 0.00004 / 0.00102 | −0.00011 / 0.00151 |
| Mean shift | Independent 20%; KM | 1000 | 0.00002 / 0.00215 | 0.00003 / 0.00174 | 0.00002 / 0.00055 | −0.00003 / 0.00081 |
| Mean shift | Dependent 40%; Cox | 300 | −0.00004 / 0.00455 | −0.00004 / 0.00371 | 0.00004 / 0.00110 | −0.00005 / 0.00167 |
| Mean shift | Dependent 40%; Cox | 1000 | −0.00014 / 0.00243 | −0.00010 / 0.00200 | 0.00002 / 0.00061 | −0.00006 / 0.00087 |
| Mean shift | Dependent 40%; KM | 300 | −0.00205 / 0.00437 | −0.00159 / 0.00342 | 0.00162 / 0.00191 | −0.00208 / 0.00260 |
| Mean shift | Dependent 40%; KM | 1000 | −0.00193 / 0.00292 | −0.00155 / 0.00233 | 0.00164 / 0.00172 | −0.00202 / 0.00219 |
| Underdispersion | Independent 20%; KM | 300 | −0.00004 / 0.00257 | −0.00004 / 0.00168 | 0.00016 / 0.00177 | −0.00016 / 0.00297 |
| Underdispersion | Independent 20%; KM | 1000 | −0.00002 / 0.00144 | 0.00003 / 0.00091 | 0.00004 / 0.00093 | −0.00009 / 0.00162 |
| Underdispersion | Dependent 40%; Cox | 300 | −0.00009 / 0.00289 | 0.00003 / 0.00187 | 0.00020 / 0.00188 | −0.00032 / 0.00345 |
| Underdispersion | Dependent 40%; Cox | 1000 | −0.00005 / 0.00164 | −0.00005 / 0.00102 | 0.00001 / 0.00101 | 0.00000 / 0.00189 |
| Underdispersion | Dependent 40%; KM | 300 | 0.00112 / 0.00289 | −0.00004 / 0.00191 | 0.00295 / 0.00350 | −0.00179 / 0.00353 |
| Underdispersion | Dependent 40%; KM | 1000 | 0.00121 / 0.00194 | −0.00005 / 0.00109 | 0.00275 / 0.00295 | −0.00149 / 0.00230 |
| Nonlinear misspecification | Independent 20%; KM | 300 | −0.00005 / 0.00640 | 0.00013 / 0.00321 | 0.00027 / 0.00350 | −0.00045 / 0.00697 |
| Nonlinear misspecification | Independent 20%; KM | 1000 | −0.00009 / 0.00361 | 0.00001 / 0.00173 | 0.00006 / 0.00183 | −0.00016 / 0.00386 |
| Nonlinear misspecification | Dependent 40%; Cox | 300 | −0.00026 / 0.00777 | 0.00001 / 0.00348 | 0.00026 / 0.00364 | −0.00053 / 0.00786 |
| Nonlinear misspecification | Dependent 40%; Cox | 1000 | 0.00006 / 0.00403 | 0.00007 / 0.00193 | 0.00001 / 0.00188 | −0.00003 / 0.00401 |
| Nonlinear misspecification | Dependent 40%; KM | 300 | 0.00000 / 0.00614 | −0.00129 / 0.00276 | 0.00335 / 0.00496 | −0.00206 / 0.00744 |
| Nonlinear misspecification | Dependent 40%; KM | 1000 | 0.00026 / 0.00351 | −0.00131 / 0.00192 | 0.00294 / 0.00358 | −0.00137 / 0.00432 |

Bias / RMSE from 1,000 Monte Carlo replicates, using deterministic reference values (Table 1). KM, marginal Kaplan–Meier; Cox, conditional Cox. KM was correctly specified under independent censoring and deliberately misspecified under dependent censoring; Cox was correctly specified under dependent censoring.

**Table 3. Empirical coverage and average confidence-interval width in the fixed-rule simulation.**

| Censoring setting | n | Percentile coverage | Normal coverage | Mean percentile width | Mean normal width |
| --- | --- | --- | --- | --- | --- |
| Independent 20%, marginal KM | 300 | 0.936 (0.005) | 0.940 (0.005) | 0.0111 | 0.0112 |
| Independent 20%, marginal KM | 1000 | 0.942 (0.004) | 0.948 (0.004) | 0.0061 | 0.0062 |
| Dependent 40%, conditional Cox | 300 | 0.943 (0.005) | 0.949 (0.004) | 0.0126 | 0.0128 |
| Dependent 40%, conditional Cox | 1000 | 0.940 (0.004) | 0.944 (0.004) | 0.0069 | 0.0070 |
| Dependent 40%, marginal KM | 300 | 0.864 (0.007) | 0.867 (0.007) | 0.0115 | 0.0117 |
| Dependent 40%, marginal KM | 1000 | 0.710 (0.007) | 0.718 (0.007) | 0.0063 | 0.0064 |

Coverage (MCSE) and mean interval widths are averaged across four prediction scenarios and eight estimands using deterministic reference contrasts. Each setting used 500 outer datasets and 300 bootstrap samples per dataset. All intervals were available. The MCSE of average coverage accounts for dependence within each outer dataset. Dependent censoring with marginal Kaplan–Meier intentionally misspecifies the censoring model. The Data Files include individual coverage MCSEs.

**Table 4. Study characteristics and analysis settings for the illustrative PBC data analysis.**

| Characteristic | Value |
| --- | --- |
| Number of participants | 416 |
| Death or liver transplantation, n (%) | 185 (44.5) |
| Median observed follow-up, years | 4.74 |
| Prediction models | Linear Cox, spline Cox, archived random survival forest |
| Evaluation interval, years | 1–5 |
| Prediction assessment | Recovered five-fold partition; Cox refitted, RSF predictions archived |
| Censoring adjustment | Hájek-normalized IPCW |
| Primary censoring distribution | Marginal Kaplan–Meier estimator |
| Bootstrap replicates | 1,000 |

IPCW, inverse probability of censoring weighting; PBC, primary biliary cholangitis. The endpoint was death or liver transplantation. Percentile-bootstrap intervals condition on the realized out-of-fold predictions and are interpreted as evaluation-conditional working intervals.

**Table 5. Integrated decomposition of pairwise Brier-risk contrasts over 1 to 5 years in the PBC data.**

| Model 1 | Model 0 | ΔIBR (95% interval) | ΔIM (95% interval) | ΔID (95% interval) | ΔIL (95% interval) |
| --- | --- | --- | --- | --- | --- |
| Linear Cox | Spline Cox | −0.0015 (−0.0058, 0.0027) | 0.0000 (−0.0002, 0.0003) | −0.0044 (−0.0082, −0.0004) | 0.0029 (−0.0026, 0.0081) |
| Linear Cox | Archived random survival forest | −0.0016 (−0.0078, 0.0048) | 0.0000 (−0.0006, 0.0005) | 0.0025 (−0.0034, 0.0083) | −0.0040 (−0.0125, 0.0046) |
| Spline Cox | Archived random survival forest | −0.0001 (−0.0059, 0.0056) | 0.0000 (−0.0005, 0.0003) | 0.0069 (0.0010, 0.0126) | −0.0069 (−0.0146, 0.0013) |

Contrasts are model 1 minus model 0; a positive $\Delta IBR$ indicates lower integrated Brier risk for model 0. The component contrasts $\Delta IM$, $\Delta ID$, and $\Delta IL$ are signed diagnostic contributions and are not separate criteria of model superiority. Integrated quantities target the prespecified 41-point trapezoidal average. Displayed values satisfy $\Delta IBR = \Delta IM + \Delta ID + \Delta IL$ up to rounding. The 95% percentile-bootstrap intervals are based on 1,000 subject-level resamples with the realized out-of-fold predictions held fixed. Because the predictions came from overlapping training folds, these are evaluation-conditional working intervals rather than established nominal confidence intervals for the full cross-fitted learning procedure.

**Supplementary Table S1. Sample-size stress analysis under covariate-dependent censoring with misspecified marginal Kaplan–Meier adjustment**

| Prediction scenario | Time summary | Estimand | n=100 | n=300 | n=1,000 | n=3,000 |
|---|---|---|---|---|---|---|
| Mean shift | Integrated (1–5 years) | ΔIBR | −0.00172 (0.00023) / 0.00723 / 0.24 | −0.00193 (0.00013) / 0.00418 / 0.46 | −0.00203 (0.00007) / 0.00227 / 0.89 | −0.00190 (0.00004) / 0.00124 / 1.53 |
| | | ΔIM | −0.00131 (0.00018) / 0.00567 / 0.23 | −0.00151 (0.00010) / 0.00330 / 0.46 | −0.00161 (0.00006) / 0.00180 / 0.90 | −0.00150 (0.00003) / 0.00098 / 1.53 |
| | | ΔID | 0.00154 (0.00006) / 0.00176 / 0.88 | 0.00161 (0.00003) / 0.00102 / 1.58 | 0.00165 (0.00002) / 0.00056 / 2.97 | 0.00166 (0.00001) / 0.00032 / 5.23 |
| | | ΔIL | −0.00195 (0.00009) / 0.00272 / 0.72 | −0.00203 (0.00005) / 0.00166 / 1.22 | −0.00207 (0.00003) / 0.00086 / 2.39 | −0.00207 (0.00002) / 0.00050 / 4.16 |
| | At 3 years | ΔR(3) | −0.00197 (0.00030) / 0.00942 / 0.21 | −0.00229 (0.00017) / 0.00550 / 0.42 | −0.00228 (0.00009) / 0.00293 / 0.78 | −0.00222 (0.00005) / 0.00165 / 1.34 |
| | | ΔM(3) | −0.00169 (0.00023) / 0.00740 / 0.23 | −0.00187 (0.00014) / 0.00434 / 0.43 | −0.00190 (0.00007) / 0.00231 / 0.82 | −0.00184 (0.00004) / 0.00129 / 1.43 |
| | | ΔD(3) | 0.00169 (0.00007) / 0.00231 / 0.73 | 0.00177 (0.00004) / 0.00134 / 1.32 | 0.00184 (0.00002) / 0.00074 / 2.48 | 0.00184 (0.00001) / 0.00042 / 4.36 |
| | | ΔL(3) | −0.00198 (0.00012) / 0.00369 / 0.54 | −0.00219 (0.00007) / 0.00227 / 0.97 | −0.00222 (0.00004) / 0.00121 / 1.84 | −0.00222 (0.00002) / 0.00069 / 3.23 |
| Underdispersion | Integrated (1–5 years) | ΔIBR | 0.00124 (0.00015) / 0.00482 / 0.26 | 0.00132 (0.00009) / 0.00281 / 0.47 | 0.00119 (0.00005) / 0.00154 / 0.78 | 0.00126 (0.00003) / 0.00087 / 1.44 |
| | | ΔIM | 0.00007 (0.00011) / 0.00356 / 0.02 | 0.00000 (0.00007) / 0.00207 / 0.00 | −0.00007 (0.00004) / 0.00113 / 0.07 | −0.00001 (0.00002) / 0.00062 / 0.02 |
| | | ΔID | 0.00287 (0.00010) / 0.00328 / 0.87 | 0.00293 (0.00006) / 0.00190 / 1.54 | 0.00274 (0.00003) / 0.00108 / 2.53 | 0.00275 (0.00002) / 0.00061 / 4.48 |
| | | ΔIL | −0.00170 (0.00018) / 0.00565 / 0.30 | −0.00160 (0.00010) / 0.00317 / 0.50 | −0.00148 (0.00006) / 0.00181 / 0.82 | −0.00147 (0.00003) / 0.00099 / 1.48 |
| | At 3 years | ΔR(3) | 0.00145 (0.00022) / 0.00692 / 0.21 | 0.00150 (0.00012) / 0.00379 / 0.40 | 0.00138 (0.00007) / 0.00213 / 0.65 | 0.00145 (0.00004) / 0.00121 / 1.20 |
| | | ΔM(3) | 0.00024 (0.00015) / 0.00459 / 0.05 | 0.00011 (0.00008) / 0.00266 / 0.04 | 0.00009 (0.00005) / 0.00144 / 0.06 | 0.00013 (0.00003) / 0.00080 / 0.16 |
| | | ΔD(3) | 0.00393 (0.00014) / 0.00429 / 0.92 | 0.00403 (0.00008) / 0.00247 / 1.63 | 0.00383 (0.00004) / 0.00141 / 2.71 | 0.00384 (0.00003) / 0.00081 / 4.77 |
| | | ΔL(3) | −0.00272 (0.00024) / 0.00774 / 0.35 | −0.00263 (0.00014) / 0.00433 / 0.61 | −0.00254 (0.00008) / 0.00249 / 1.02 | −0.00252 (0.00004) / 0.00137 / 1.84 |
| Nonlinear misspecification | Integrated (1–5 years) | ΔIBR | 0.00019 (0.00038) / 0.01203 / 0.02 | 0.00025 (0.00021) / 0.00656 / 0.04 | 0.00025 (0.00011) / 0.00353 / 0.07 | 0.00023 (0.00006) / 0.00201 / 0.11 |
| | | ΔIM | −0.00115 (0.00015) / 0.00466 / 0.25 | −0.00136 (0.00008) / 0.00254 / 0.53 | −0.00130 (0.00005) / 0.00142 / 0.92 | −0.00140 (0.00002) / 0.00079 / 1.78 |
| | | ΔID | 0.00318 (0.00020) / 0.00648 / 0.49 | 0.00326 (0.00012) / 0.00372 / 0.88 | 0.00295 (0.00007) / 0.00211 / 1.40 | 0.00291 (0.00004) / 0.00120 / 2.41 |
| | | ΔIL | −0.00184 (0.00043) / 0.01368 / 0.13 | −0.00166 (0.00024) / 0.00767 / 0.22 | −0.00140 (0.00013) / 0.00413 / 0.34 | −0.00128 (0.00008) / 0.00238 / 0.54 |
| | At 3 years | ΔR(3) | −0.00016 (0.00051) / 0.01615 / 0.01 | 0.00000 (0.00029) / 0.00904 / 0.00 | −0.00014 (0.00016) / 0.00493 / 0.03 | −0.00009 (0.00009) / 0.00276 / 0.03 |
| | | ΔM(3) | −0.00135 (0.00020) / 0.00639 / 0.21 | −0.00163 (0.00011) / 0.00354 / 0.46 | −0.00161 (0.00006) / 0.00196 / 0.82 | −0.00169 (0.00003) / 0.00109 / 1.55 |
| | | ΔD(3) | 0.00434 (0.00024) / 0.00774 / 0.56 | 0.00446 (0.00014) / 0.00446 / 1.00 | 0.00410 (0.00008) / 0.00252 / 1.63 | 0.00407 (0.00005) / 0.00145 / 2.81 |
| | | ΔL(3) | −0.00315 (0.00054) / 0.01707 / 0.18 | −0.00283 (0.00031) / 0.00967 / 0.29 | −0.00263 (0.00017) / 0.00531 / 0.49 | −0.00248 (0.00009) / 0.00300 / 0.82 |

Cells show bias (Monte Carlo standard error) / empirical SD / |Bias|/SD. Bias was recalculated against deterministic reference contrasts using archived summaries of 1,000 datasets. Approximately 40% covariate-dependent censoring; deliberately misspecified marginal Kaplan–Meier (KM) adjustment. Monte Carlo standard error = $SD/\sqrt{M}$.

# Supplementary Table S2. Empirical coverage probabilities of 95% confidence intervals in the fixed-rule simulation

| Prediction scenario | Censoring / adjustment | n | Integrated contrasts (1–5 years) | | | | Contrasts at 3 years | | | |
|---|---|---|---|---|---|---|---|---|---|---|
| | | | **ΔIBR** | **ΔIM** | **ΔID** | **ΔIL** | **ΔR(3)** | **ΔM(3)** | **ΔD(3)** | **ΔL(3)** |
| Mean shift | Independent, 20% marginal KM | 300 | 0.940 / 0.944 | 0.938 / 0.942 | 0.952 / 0.956 | 0.926 / 0.936 | 0.940 / 0.946 | 0.932 / 0.930 | 0.952 / 0.958 | 0.936 / 0.938 |
| | | 1000 | 0.940 / 0.938 | 0.940 / 0.946 | 0.950 / 0.954 | 0.940 / 0.954 | 0.942 / 0.946 | 0.936 / 0.942 | 0.956 / 0.962 | 0.942 / 0.946 |
| | Dependent, 40% conditional Cox | 300 | 0.950 / 0.948 | 0.938 / 0.958 | 0.942 / 0.942 | 0.940 / 0.944 | 0.944 / 0.948 | 0.940 / 0.944 | 0.932 / 0.936 | 0.934 / 0.946 |
| | | 1000 | 0.938 / 0.942 | 0.942 / 0.944 | 0.924 / 0.930 | 0.924 / 0.918 | 0.952 / 0.948 | 0.944 / 0.946 | 0.936 / 0.936 | 0.936 / 0.940 |
| | Dependent, 40% marginal KM | 300 | 0.930 / 0.936 | 0.936 / 0.942 | 0.660 / 0.642 | 0.750 / 0.746 | 0.920 / 0.926 | 0.920 / 0.932 | 0.724 / 0.706 | 0.832 / 0.830 |
| | | 1000 | 0.826 / 0.840 | 0.830 / 0.852 | 0.174 / 0.162 | 0.374 / 0.362 | 0.870 / 0.888 | 0.864 / 0.870 | 0.314 / 0.312 | 0.562 / 0.576 |
| Underdispersion | Independent, 20% marginal KM | 300 | 0.932 / 0.926 | 0.926 / 0.928 | 0.940 / 0.944 | 0.954 / 0.956 | 0.924 / 0.930 | 0.930 / 0.928 | 0.932 / 0.940 | 0.942 / 0.942 |
| | | 1000 | 0.936 / 0.948 | 0.956 / 0.956 | 0.938 / 0.944 | 0.952 / 0.960 | 0.934 / 0.944 | 0.950 / 0.950 | 0.936 / 0.944 | 0.954 / 0.954 |
| | Dependent, 40% conditional Cox | 300 | 0.934 / 0.934 | 0.944 / 0.950 | 0.940 / 0.948 | 0.938 / 0.932 | 0.938 / 0.950 | 0.942 / 0.958 | 0.944 / 0.950 | 0.958 / 0.956 |
| | | 1000 | 0.912 / 0.916 | 0.944 / 0.942 | 0.934 / 0.940 | 0.938 / 0.946 | 0.932 / 0.936 | 0.950 / 0.956 | 0.940 / 0.946 | 0.952 / 0.952 |
| | Dependent, 40% marginal KM | 300 | 0.912 / 0.908 | 0.928 / 0.942 | 0.678 / 0.704 | 0.920 / 0.928 | 0.922 / 0.918 | 0.946 / 0.964 | 0.622 / 0.658 | 0.900 / 0.908 |
| | | 1000 | 0.866 / 0.882 | 0.952 / 0.958 | 0.234 / 0.254 | 0.856 / 0.880 | 0.880 / 0.892 | 0.952 / 0.954 | 0.192 / 0.202 | 0.824 / 0.836 |
| Nonlinear misspecification | Independent, 20% marginal KM | 300 | 0.940 / 0.946 | 0.936 / 0.938 | 0.926 / 0.932 | 0.948 / 0.950 | 0.922 / 0.934 | 0.926 / 0.934 | 0.924 / 0.934 | 0.936 / 0.934 |
| | | 1000 | 0.944 / 0.946 | 0.950 / 0.958 | 0.928 / 0.932 | 0.942 / 0.950 | 0.928 / 0.938 | 0.956 / 0.958 | 0.932 / 0.944 | 0.936 / 0.944 |
| | Dependent, 40% conditional Cox | 300 | 0.952 / 0.958 | 0.952 / 0.950 | 0.942 / 0.948 | 0.936 / 0.944 | 0.956 / 0.956 | 0.948 / 0.952 | 0.942 / 0.944 | 0.952 / 0.954 |
| | | 1000 | 0.946 / 0.958 | 0.950 / 0.954 | 0.946 / 0.954 | 0.940 / 0.952 | 0.960 / 0.976 | 0.942 / 0.946 | 0.950 / 0.954 | 0.954 / 0.952 |
| | Dependent, 40% marginal KM | 300 | 0.948 / 0.950 | 0.902 / 0.888 | 0.836 / 0.846 | 0.956 / 0.954 | 0.940 / 0.946 | 0.910 / 0.904 | 0.816 / 0.826 | 0.940 / 0.946 |
| | | 1000 | 0.944 / 0.956 | 0.836 / 0.830 | 0.696 / 0.702 | 0.944 / 0.948 | 0.940 / 0.948 | 0.892 / 0.876 | 0.614 / 0.616 | 0.920 / 0.924 |
| Near-null | Independent, 20% marginal KM | 300 | 0.932 / 0.934 | 0.928 / 0.938 | 0.956 / 0.962 | 0.936 / 0.944 | 0.934 / 0.940 | 0.928 / 0.928 | 0.946 / 0.954 | 0.944 / 0.944 |
| | | 1000 | 0.944 / 0.944 | 0.938 / 0.946 | 0.944 / 0.952 | 0.946 / 0.950 | 0.936 / 0.944 | 0.946 / 0.950 | 0.934 / 0.940 | 0.940 / 0.938 |
| | Dependent, 40% conditional Cox | 300 | 0.950 / 0.948 | 0.946 / 0.966 | 0.942 / 0.948 | 0.940 / 0.946 | 0.952 / 0.952 | 0.940 / 0.948 | 0.926 / 0.938 | 0.954 / 0.958 |
| | | 1000 | 0.936 / 0.940 | 0.936 / 0.942 | 0.926 / 0.934 | 0.940 / 0.938 | 0.940 / 0.948 | 0.934 / 0.946 | 0.932 / 0.934 | 0.942 / 0.948 |
| | Dependent, 40% marginal KM | 300 | 0.926 / 0.938 | 0.938 / 0.950 | 0.716 / 0.692 | 0.782 / 0.784 | 0.926 / 0.924 | 0.930 / 0.934 | 0.808 / 0.788 | 0.870 / 0.880 |
| | | 1000 | 0.828 / 0.852 | 0.872 / 0.880 | 0.266 / 0.258 | 0.424 / 0.442 | 0.870 / 0.890 | 0.890 / 0.902 | 0.552 / 0.546 | 0.670 / 0.682 |

Cells show percentile / normal coverage against the deterministic reference contrasts. Each estimate used 500 outer datasets and 300 bootstrap resamples. All intervals were available; conditional and joint coverage coincide. The Data Files include individual coverage MCSEs. KM, Kaplan–Meier.

# Supplementary Table S3. Average widths of 95% confidence intervals

| Prediction scenario | Censoring / adjustment | n | Integrated contrasts (1–5 years) | | | | Contrasts at 3 years | | | |
|---|---|---|---|---|---|---|---|---|---|---|
| | | | **ΔIBR** | **ΔIM** | **ΔID** | **ΔIL** | **ΔR(3)** | **ΔM(3)** | **ΔD(3)** | **ΔL(3)** |
| Mean shift | Independent, 20% marginal KM | 300 | 0.0152 / 0.0154 | 0.0123 / 0.0125 | 0.0039 / 0.0039 | 0.0058 / 0.0059 | 0.0201 / 0.0204 | 0.0163 / 0.0165 | 0.0052 / 0.0053 | 0.0081 / 0.0082 |
| | | 1000 | 0.0083 / 0.0084 | 0.0067 / 0.0068 | 0.0021 / 0.0022 | 0.0032 / 0.0033 | 0.0110 / 0.0112 | 0.0089 / 0.0090 | 0.0029 / 0.0029 | 0.0044 / 0.0045 |
| | Dependent, 40% conditional Cox | 300 | 0.0166 / 0.0168 | 0.0135 / 0.0136 | 0.0042 / 0.0043 | 0.0063 / 0.0064 | 0.0227 / 0.0230 | 0.0186 / 0.0189 | 0.0058 / 0.0059 | 0.0089 / 0.0090 |
| | | 1000 | 0.0091 / 0.0092 | 0.0074 / 0.0075 | 0.0024 / 0.0024 | 0.0035 / 0.0035 | 0.0124 / 0.0126 | 0.0102 / 0.0103 | 0.0032 / 0.0033 | 0.0049 / 0.0050 |
| | Dependent, 40% marginal KM | 300 | 0.0158 / 0.0160 | 0.0125 / 0.0127 | 0.0039 / 0.0039 | 0.0061 / 0.0062 | 0.0208 / 0.0211 | 0.0164 / 0.0166 | 0.0051 / 0.0052 | 0.0084 / 0.0085 |
| | | 1000 | 0.0086 / 0.0088 | 0.0068 / 0.0069 | 0.0021 / 0.0022 | 0.0034 / 0.0034 | 0.0114 / 0.0116 | 0.0089 / 0.0091 | 0.0028 / 0.0028 | 0.0046 / 0.0047 |
| Underdispersion | Independent, 20% marginal KM | 300 | 0.0101 / 0.0102 | 0.0064 / 0.0065 | 0.0065 / 0.0066 | 0.0115 / 0.0116 | 0.0141 / 0.0143 | 0.0081 / 0.0082 | 0.0085 / 0.0086 | 0.0163 / 0.0165 |
| | | 1000 | 0.0055 / 0.0056 | 0.0035 / 0.0035 | 0.0035 / 0.0036 | 0.0063 / 0.0064 | 0.0077 / 0.0079 | 0.0044 / 0.0044 | 0.0047 / 0.0047 | 0.0090 / 0.0091 |
| | Dependent, 40% conditional Cox | 300 | 0.0110 / 0.0112 | 0.0069 / 0.0070 | 0.0073 / 0.0074 | 0.0132 / 0.0134 | 0.0163 / 0.0166 | 0.0091 / 0.0092 | 0.0100 / 0.0101 | 0.0197 / 0.0199 |
| | | 1000 | 0.0061 / 0.0062 | 0.0037 / 0.0038 | 0.0041 / 0.0041 | 0.0072 / 0.0074 | 0.0090 / 0.0091 | 0.0050 / 0.0051 | 0.0055 / 0.0056 | 0.0108 / 0.0110 |
| | Dependent, 40% marginal KM | 300 | 0.0108 / 0.0109 | 0.0079 / 0.0079 | 0.0074 / 0.0075 | 0.0123 / 0.0125 | 0.0149 / 0.0151 | 0.0102 / 0.0103 | 0.0096 / 0.0097 | 0.0171 / 0.0173 |
| | | 1000 | 0.0059 / 0.0060 | 0.0043 / 0.0043 | 0.0041 / 0.0041 | 0.0067 / 0.0068 | 0.0081 / 0.0082 | 0.0055 / 0.0056 | 0.0053 / 0.0053 | 0.0094 / 0.0095 |
| Nonlinear misspecification | Independent, 20% marginal KM | 300 | 0.0252 / 0.0255 | 0.0122 / 0.0123 | 0.0128 / 0.0130 | 0.0268 / 0.0272 | 0.0352 / 0.0356 | 0.0167 / 0.0170 | 0.0152 / 0.0154 | 0.0345 / 0.0350 |
| | | 1000 | 0.0139 / 0.0140 | 0.0066 / 0.0067 | 0.0070 / 0.0071 | 0.0147 / 0.0150 | 0.0194 / 0.0196 | 0.0090 / 0.0092 | 0.0084 / 0.0085 | 0.0191 / 0.0193 |
| | Dependent, 40% conditional Cox | 300 | 0.0287 / 0.0291 | 0.0132 / 0.0133 | 0.0143 / 0.0144 | 0.0296 / 0.0301 | 0.0426 / 0.0431 | 0.0189 / 0.0191 | 0.0173 / 0.0175 | 0.0396 / 0.0402 |
| | | 1000 | 0.0158 / 0.0160 | 0.0071 / 0.0072 | 0.0079 / 0.0080 | 0.0164 / 0.0166 | 0.0232 / 0.0236 | 0.0101 / 0.0103 | 0.0095 / 0.0097 | 0.0218 / 0.0221 |
| | Dependent, 40% marginal KM | 300 | 0.0250 / 0.0253 | 0.0102 / 0.0103 | 0.0143 / 0.0145 | 0.0290 / 0.0294 | 0.0346 / 0.0351 | 0.0141 / 0.0143 | 0.0171 / 0.0173 | 0.0369 / 0.0375 |
| | | 1000 | 0.0136 / 0.0139 | 0.0055 / 0.0056 | 0.0079 / 0.0080 | 0.0159 / 0.0162 | 0.0189 / 0.0192 | 0.0076 / 0.0077 | 0.0094 / 0.0095 | 0.0203 / 0.0206 |
| Near-null | Independent, 20% marginal KM | 300 | 0.0013 / 0.0014 | 0.0011 / 0.0011 | 0.0003 / 0.0003 | 0.0005 / 0.0005 | 0.0018 / 0.0018 | 0.0014 / 0.0014 | 0.0004 / 0.0004 | 0.0007 / 0.0008 |
| | | 1000 | 0.0007 / 0.0007 | 0.0006 / 0.0006 | 0.0002 / 0.0002 | 0.0003 / 0.0003 | 0.0010 / 0.0010 | 0.0008 / 0.0008 | 0.0002 / 0.0002 | 0.0004 / 0.0004 |
| | Dependent, 40% conditional Cox | 300 | 0.0015 / 0.0015 | 0.0012 / 0.0012 | 0.0004 / 0.0004 | 0.0006 / 0.0006 | 0.0020 / 0.0021 | 0.0016 / 0.0016 | 0.0005 / 0.0005 | 0.0008 / 0.0008 |
| | | 1000 | 0.0008 / 0.0008 | 0.0006 / 0.0006 | 0.0002 / 0.0002 | 0.0003 / 0.0003 | 0.0011 / 0.0011 | 0.0009 / 0.0009 | 0.0003 / 0.0003 | 0.0005 / 0.0005 |
| | Dependent, 40% marginal KM | 300 | 0.0014 / 0.0014 | 0.0011 / 0.0011 | 0.0003 / 0.0003 | 0.0006 / 0.0006 | 0.0018 / 0.0019 | 0.0014 / 0.0014 | 0.0004 / 0.0004 | 0.0008 / 0.0008 |
| | | 1000 | 0.0008 / 0.0008 | 0.0006 / 0.0006 | 0.0002 / 0.0002 | 0.0003 / 0.0003 | 0.0010 / 0.0010 | 0.0008 / 0.0008 | 0.0002 / 0.0002 | 0.0004 / 0.0004 |

Cells show mean percentile-bootstrap width / mean normal-approximation width. Each value is based on all 500 outer Monte Carlo datasets, with 300 bootstrap samples per dataset. All intervals were available. KM, Kaplan–Meier.

# Supplementary note: positivity of the simulation design

In the final simulation design, X1 was sampled from a standard normal distribution truncated to $[-3,3]$, X2 from Bernoulli(0.5), and X3 from Uniform$(-1,1)$. Under the covariate-dependent censoring linear predictor $0.75X1-0.55X2+0.35X3$, the maximum possible linear predictor is 2.6. Because the two simulation studies calibrated the dependent-censoring rate separately, their 5-year lower bounds for the true censoring survival were $4.84\times10^{-}4$ and $4.90\times10^{-}4$, respectively. Both are above the numerical rejection threshold of $10^{-12}$ in the supplied simulation implementation. This comparison does not establish a lower bound for estimated censoring survival in every replicate. The final data-generating mechanisms therefore satisfy the stated uniform positivity condition over the 1–5-year evaluation interval.

## Supplementary Table S4. Time-specific Brier-risk and component contrasts with pointwise 95% percentile-bootstrap intervals

| Comparison | Time, years | $\Delta R(t)$, estimate (95% interval) | $\Delta M(t)$, estimate (95% interval) | $\Delta D(t)$, estimate (95% interval) | $\Delta L(t)$, estimate (95% interval) |
| --- | --- | --- | --- | --- | --- |
| Linear Cox vs spline Cox | 1 | 0.0003 (−0.0033, 0.0038) | 0.0000 (−0.0001, 0.0001) | 0.0000 (−0.0027, 0.0024) | 0.0004 (−0.0039, 0.0044) |
| Linear Cox vs spline Cox | 2 | 0.0004 (−0.0047, 0.0055) | 0.0000 (−0.0003, 0.0002) | −0.0013 (−0.0051, 0.0026) | 0.0018 (−0.0038, 0.0070) |
| Linear Cox vs spline Cox | 3 | −0.0021 (−0.0078, 0.0039) | 0.0000 (−0.0003, 0.0003) | −0.0042 (−0.0086, 0.0007) | 0.0021 (−0.0048, 0.0091) |
| Linear Cox vs spline Cox | 4 | −0.0040 (−0.0103, 0.0020) | 0.0000 (−0.0004, 0.0004) | −0.0069 (−0.0114, −0.0022) | 0.0030 (−0.0044, 0.0102) |
| Linear Cox vs spline Cox | 5 | −0.0048 (−0.0111, 0.0018) | 0.0000 (−0.0004, 0.0005) | −0.0107 (−0.0146, −0.0063) | 0.0059 (−0.0011, 0.0125) |
| Linear Cox vs random survival forest | 1 | −0.0004 (−0.0065, 0.0058) | 0.0000 (−0.0002, 0.0002) | 0.0032 (−0.0012, 0.0092) | −0.0036 (−0.0131, 0.0046) |
| Linear Cox vs random survival forest | 2 | 0.0013 (−0.0066, 0.0092) | 0.0000 (−0.0004, 0.0003) | 0.0072 (0.0004, 0.0155) | −0.0058 (−0.0178, 0.0044) |
| Linear Cox vs random survival forest | 3 | 0.0001 (−0.0087, 0.0088) | −0.0001 (−0.0009, 0.0007) | 0.0039 (−0.0029, 0.0116) | −0.0038 (−0.0149, 0.0067) |
| Linear Cox vs random survival forest | 4 | −0.0032 (−0.0121, 0.0052) | 0.0000 (−0.0008, 0.0008) | −0.0001 (−0.0066, 0.0065) | −0.0032 (−0.0134, 0.0066) |
| Linear Cox vs random survival forest | 5 | −0.0083 (−0.0180, 0.0019) | 0.0001 (−0.0008, 0.0010) | −0.0045 (−0.0110, 0.0018) | −0.0038 (−0.0159, 0.0085) |
| Spline Cox vs random survival forest | 1 | −0.0007 (−0.0066, 0.0054) | 0.0000 (−0.0002, 0.0002) | 0.0033 (−0.0010, 0.0089) | −0.0040 (−0.0132, 0.0035) |
| Spline Cox vs random survival forest | 2 | 0.0009 (−0.0066, 0.0081) | 0.0000 (−0.0003, 0.0003) | 0.0085 (0.0019, 0.0161) | −0.0076 (−0.0185, 0.0014) |
| Spline Cox vs random survival forest | 3 | 0.0021 (−0.0063, 0.0109) | −0.0001 (−0.0007, 0.0006) | 0.0081 (0.0014, 0.0152) | −0.0059 (−0.0155, 0.0046) |
| Spline Cox vs random survival forest | 4 | 0.0007 (−0.0073, 0.0091) | 0.0000 (−0.0006, 0.0006) | 0.0069 (0.0008, 0.0130) | −0.0061 (−0.0153, 0.0035) |
| Spline Cox vs random survival forest | 5 | −0.0035 (−0.0125, 0.0058) | 0.0000 (−0.0006, 0.0006) | 0.0062 (0.0002, 0.0118) | −0.0097 (−0.0203, 0.0010) |

Contrasts are the first named model minus the second named model. The pointwise 95% percentile-bootstrap intervals are based on 1,000 subject-level resamples in which the realized out-of-fold predictions were held fixed. Accordingly, they are reported as evaluation-conditional working intervals rather than as confidence intervals for the full cross-fitted learning procedure; they do not include model-development or fold-selection uncertainty. RSF, random survival forest.

**Supplementary Table S5. Diagnostics for inverse-probability-of-censoring weights**

| Time, years | Number at risk | Sum of IPCW weights | Effective sample size | Maximum weight |
| --- | --- | --- | --- | --- |
| 1 | 387 | 416.0000 | 416.0000 | 1.0000 |
| 2 | 364 | 416.0000 | 414.9997 | 1.0027 |
| 3 | 311 | 415.9938 | 401.9010 | 1.0432 |
| 4 | 244 | 415.9854 | 354.5396 | 1.2278 |
| 5 | 196 | 415.9854 | 320.4848 | 1.4101 |

IPCW weights were based on the marginal Kaplan–Meier estimator of the censoring distribution and were used through the Hájek-normalized empirical operator. Numbers at risk describe follow-up support only. Individuals with an observed event before a given horizon also contribute through their event-time IPCW weights. Because the same censoring weights were used for all candidate rules at a given horizon, the diagnostics are common to all pairwise comparisons. Model-specific signed mean errors were calculated as the weighted mean prediction minus the weighted event proportion. At 1, 3 and 5 years these were 0.0022, −0.0015, −0.0081 (linear Cox), 0.0033, 0.0014, −0.0042 (spline Cox), 0.0036, 0.0088, 0.0010 (archived RSF). Across the 41 horizons, the maximum absolute error divided by its pointwise working standard error was 0.43, 0.45, 0.62, respectively. Standard errors are sample standard deviations across 1,000 subject bootstrap resamples, holding the revised predictions fixed and re-estimating the marginal censoring curve.

## Supplementary Table S6. Diagnostic sensitivity analysis using conditional Cox censoring adjustment

| Model 1 | Model 0 | Censoring adjustment | ΔIBR<br>(95% interval) | ΔIM<br>(95% interval) | ΔID<br>(95% interval) | ΔIL<br>(95% interval) |
|---|---|---|---|---|---|---|
| Linear Cox | Spline Cox | Primary: marginal Kaplan-Meier | −0.0015 (−0.0058, 0.0027) | 0.0000 (−0.0002, 0.0003) | −0.0044 (−0.0082, −0.0004) | 0.0029 (−0.0026, 0.0081) |
| Linear Cox | Spline Cox | Sensitivity: conditional Cox | −0.0012 (−0.0054, 0.0033) | 0.0000 (−0.0002, 0.0002) | −0.0043 (−0.0083, −0.0006) | 0.0031 (−0.0021, 0.0084) |
| Linear Cox | Random survival forest | Primary: marginal Kaplan-Meier | −0.0016 (−0.0078, 0.0048) | 0.0000 (−0.0006, 0.0005) | 0.0025 (−0.0034, 0.0083) | −0.0040 (−0.0125, 0.0046) |
| Linear Cox | Random survival forest | Sensitivity: conditional Cox | −0.0015 (−0.0078, 0.0052) | 0.0000 (−0.0006, 0.0004) | 0.0025 (−0.0034, 0.0086) | −0.0040 (−0.0126, 0.0043) |
| Spline Cox | Random survival forest | Primary: marginal Kaplan-Meier | −0.0001 (−0.0059, 0.0056) | 0.0000 (−0.0005, 0.0003) | 0.0069 (0.0010, 0.0126) | −0.0069 (−0.0146, 0.0013) |
| Spline Cox | Random survival forest | Sensitivity: conditional Cox | −0.0003 (−0.0061, 0.0059) | 0.0000 (−0.0005, 0.0003) | 0.0069 (0.0013, 0.0122) | −0.0071 (−0.0148, 0.0001) |

The conditional Cox censoring model used the same baseline predictors. All 1,000 bootstrap fits completed, but 348 produced potentially infinite coefficient warnings; the original-sample fit produced none. The maximum bootstrap weight was 6.45. Similar point estimates do not establish valid conditional-IPCW inference. These results are diagnostic only.

# Supplementary Table S7. Diagnostic simulation at exact first-order degeneracy

| Estimand | Truth | Bias | SD | RMSE | Coverage P / N | Width P / N |
| --- | --- | --- | --- | --- | --- | --- |
| $\Delta R(3)$ | 0.069138 | 0.001186 | 0.012385 | 0.012430 | 0.926 / 0.924 | 0.04573 / 0.04624 |
| $\Delta M(3)$ | 0.000000 | 0.000310 | 0.000819 | 0.000875 | 0.992 / 1.000 | 0.00536 / 0.00526 |
| $\Delta D(3)$ | −0.069138 | −0.000023 | 0.004836 | 0.004831 | 0.952 / 0.954 | 0.01861 / 0.01887 |
| $\Delta L(3)$ | 0.138276 | 0.000899 | 0.015174 | 0.015186 | 0.930 / 0.928 | 0.05560 / 0.05644 |
| $\Delta IBR$ | 0.063103 | 0.000756 | 0.008933 | 0.008956 | 0.936 / 0.940 | 0.03419 / 0.03467 |
| $\Delta IM$ | 0.000000 | 0.000263 | 0.000649 | 0.000700 | 0.992 / 1.000 | 0.00418 / 0.00412 |
| $\Delta ID$ | −0.063103 | −0.000007 | 0.004129 | 0.004125 | 0.952 / 0.954 | 0.01598 / 0.01620 |
| $\Delta IL$ | 0.126207 | 0.000499 | 0.011550 | 0.011550 | 0.930 / 0.926 | 0.04376 / 0.04448 |

P / N, percentile bootstrap / bootstrap-standard-error normal approximation. Independent censoring (approximately 20%); $n=300$, 500 datasets and 300 bootstrap resamples per dataset. The oracle and marginal-risk constant rule had zero population signed mean error at all horizons. This separate R diagnostic was not included in Table 3 or Supplementary Tables S2–S3.

# Supplementary Table S8. Additional exploratory censoring-adjustment sensitivity analysis

| Comparison / adjustment | ΔIBR | ΔIM | ΔID | ΔIL |
| --- | --- | --- | --- | --- |
| Linear − spline<br>Marginal KM | -0.00151<br>(-0.00618, 0.00289) | 0.00000<br>(-0.00025, 0.00023) | -0.00438<br>(-0.00836, -0.00066) | 0.00287<br>(-0.00241, 0.00790) |
| Linear − spline<br>Stratified KM | -0.00148<br>(-0.00620, 0.00300) | 0.00000<br>(-0.00026, 0.00021) | -0.00441<br>(-0.00841, -0.00070) | 0.00294<br>(-0.00238, 0.00801) |
| Linear − spline<br>Aalen, repaired | -0.00143<br>(-0.00615, 0.00305) | -0.00001<br>(-0.00026, 0.00020) | -0.00444<br>(-0.00847, -0.00073) | 0.00302<br>(-0.00228, 0.00803) |
| Linear − RSF<br>Marginal KM | -0.00158<br>(-0.00826, 0.00436) | -0.00004<br>(-0.00064, 0.00049) | 0.00249<br>(-0.00343, 0.00805) | -0.00403<br>(-0.01248, 0.00416) |
| Linear − RSF<br>Stratified KM | -0.00145<br>(-0.00794, 0.00461) | -0.00005<br>(-0.00064, 0.00048) | 0.00254<br>(-0.00340, 0.00806) | -0.00395<br>(-0.01239, 0.00409) |
| Linear − RSF<br>Aalen, repaired | -0.00134<br>(-0.00793, 0.00471) | -0.00006<br>(-0.00065, 0.00044) | 0.00256<br>(-0.00338, 0.00810) | -0.00384<br>(-0.01227, 0.00420) |
| Spline − RSF<br>Marginal KM | -0.00007<br>(-0.00586, 0.00596) | -0.00004<br>(-0.00045, 0.00035) | 0.00687<br>(0.00117, 0.01269) | -0.00690<br>(-0.01427, 0.00073) |
| Spline − RSF<br>Stratified KM | 0.00003<br>(-0.00577, 0.00616) | -0.00005<br>(-0.00046, 0.00035) | 0.00695<br>(0.00124, 0.01273) | -0.00688<br>(-0.01428, 0.00078) |
| Spline − RSF<br>Aalen, repaired | 0.00009<br>(-0.00577, 0.00621) | -0.00005<br>(-0.00047, 0.00034) | 0.00700<br>(0.00123, 0.01285) | -0.00686<br>(-0.01428, 0.00079) |

Estimates (95% percentile-bootstrap working intervals), first model minus second. Predictions were fixed; all 1,000 resamples per adjustment succeeded. Stratified KM used the sample medians of albumin (3.535 g/dL) and log prothrombin time (2.360854), yielding four strata of 74–134 participants. The additive-hazard estimator used these two standardized covariates and replaced the raw cumulative hazard by its running maximum including zero. Maximum corrections were 0.533 in the original sample and 1.160 across bootstrap samples (median 0.467); all bootstrap samples required repair. Across resamples and horizons, maximum weights were 1.628, 2.941 and 4.346, and minimum ESS values were 285.7, 268.5 and 272.9, respectively, in the order shown. These analyses do not establish correct censoring adjustment. The marginal KM intervals here use the separate common sensitivity-analysis resamples, not the main-analysis resamples.

# Supplementary note: PBC implementation and diagnostics

## Prediction reconstruction.

We recovered the original common five-fold assignment and uniquely matched all 416 records to the prediction archive using observed follow-up, event status and baseline predictors. The linear and spline Cox models were refitted within the recovered training folds using Breslow ties; held-out cumulative event probabilities used a common reference for the baseline cumulative hazard and linear predictor and were checked against direct Breslow risk-set calculations. Saved RSF out-of-fold predictions were linked to the same evaluation records and horizons. The archived prediction matrices and fold mapping reproduce the evaluation; the Data Files README describes the provenance and scope of model-training reproducibility.

## Censoring sensitivity procedures.

As an exploratory sensitivity analysis, we fitted a Cox model for censoring using the same baseline covariates and examined model convergence and weight diagnostics. Gerds and Schumacher previously reported covariate-dependent censoring and possible time-varying censoring effects of albumin and prothrombin time in a related PBC dataset.(3) Their dataset and evaluation procedures were not identical to ours, but this finding motivates caution in interpreting the marginal analysis. We additionally examined two exploratory censoring adjustments using albumin and log-transformed prothrombin time: stratified Kaplan–Meier in four strata defined by the two sample medians, and an additive-hazard estimator with a monotonicity repair. The latter replaced each subject-specific raw cumulative censoring hazard by its running maximum including zero before exponentiation. The strata cutpoints and covariate scaling were held fixed across bootstrap samples. For these two adjustments and a marginal Kaplan–Meier reference, we used a common set of 1,000 subject-level bootstrap resamples with fixed out-of-fold predictions; no weights were truncated.

## Marginal IPCW weight diagnostics.

The empirical identity held to floating-point precision at every horizon. The weight sums at 1, 2, 3, 4 and 5 years were 416.0000, 416.0000, 415.9938, 415.9854 and 415.9854, respectively ($n=416$; Supplementary Table S5). Four observed times through year 5 had both events and censorings (days 943, 1067, 1170 and 1434). Thus the normalized and HT scales were nearly identical in this application. The maximum weight at 5 years was 1.41 and the effective sample size was 320.5.

# Appendix A. Mathematical results

## Theorem A1. Full-data decomposition

For a prediction rule $p_k(t,X), k \in \{0,1\}$, let $Y_t = I(T \le t)$ and $r_t(X) = E(Y_t | X)$. Then $R_k(t) = E\{(Y_t - p_k)^2\} = U(t) + M_k(t) + D_k(t) + L_k(t)$, where $U(t) = E\{r_t(1 - r_t)\}$, $M_k(t) = \{E(p_k) - E(Y_t)\}^2$, $D_k(t) = Var(p_k) - Var(r_t)$, and $L_k(t) = -2Cov\{r_t, p_k - r_t\}$. Equivalently, $M_k + D_k + L_k = E\{(p_k - r_t)^2\}$.

***Proof***

Suppress the time index and write $p = p_k(t,X)$ and $r = E(Y|X)$. Since $p - r$ is measurable given $X$ and $E(Y - r|X) = 0$, the cross term $E\{(Y - r)(p - r)\}$ vanishes. Hence $R_k = U + E\{(p - r)^2\}$, and, with $\mu_k = E(p)$ and $\mu = E(r)$,

$$E\{(p - r)^2\} = (\mu_k - \mu)^2 + \mathrm{Var}(p) + \mathrm{Var}(r) - 2\mathrm{Cov}(p,r)$$

$$E\{(p - r)^2\} = (\mu_k - \mu)^2 + \{\mathrm{Var}(p) - \mathrm{Var}(r)\} - 2\mathrm{Cov}(r, p - r) = M_k + D_k + L_k.$$

## Theorem A2. Observable representation of the pairwise alignment contrast

For $q_t(X) = p_1(t,X) - p_0(t,X)$, $\Delta L(t) = -2Cov\{r_t(X), q_t(X)\} = -2Cov\{Y_t, q_t(X)\}$. Hence $\Delta R(t) = \Delta M(t) + \Delta D(t) + \Delta L(t)$ can be expressed without estimating individual latent risk.

***Proof***

Because $q_t(X) = p_1(t,X) - p_0(t,X)$ is X-measurable, $E\{Y_t\, q_t(X)\} = E[E(Y_t | X)q_t(X)] = E\{r_t(X)q_t(X)\}$, and $E(Y_t) = E\{r_t(X)\}$. Therefore $\mathrm{Cov}\{Y_t, q_t(X)\} = \mathrm{Cov}\{r_t(X), q_t(X)\}$.

## Proposition A1. Exact normalized IPCW empirical identity and relation to the Horvitz–Thompson scale

Let nonnegative weights $w_i(t)$ have positive total mass, and define the Hájek-normalized empirical operator

$$\hat{P}\boxed{?}^{H}(f) = [\Sigma_i\, w_i(t)\, f_i] / [\Sigma_i\, w_i(t)].$$

If the total contrast and all component moments are calculated under this same normalized empirical probability measure, then

$$\widehat{\Delta R}^{H}(t) = \widehat{\Delta M}^{H}(t) + \widehat{\Delta D}^{H}(t) + \widehat{\Delta L}^{H}(t)$$

holds exactly up to floating-point rounding. Let $\bar{w}(t) = n^{-1}\Sigma_i w_i(t)$ denote the empirical weight mass. The conventional Horvitz–Thompson-type total contrast satisfies

$$\Delta \hat{R}^{HT}(t) = \bar{w}(t)\, \Delta \hat{R}^{H}(t).$$

Rescaling each normalized component by the same mass, $\widehat{\Delta C}^{HT}(t) = \overline{w}(t)\widehat{\Delta C}^{H}(t)$ for $C \in \{M,D,L\}$, gives the HT-scale decomposition. Its components are rescaled normalized moments.

***Proof***

Write $Q = \hat{P}_t^H$, $m_k = Qp_k$, $m_Y = QY$, $v_k = Q(p_k^2) - m_k^2$, and $q = p_1 - p_0$, with the observable outcome on positive-weight records denoted by $Y$. The two $Q(Y^2)$ terms cancel. Substituting the second-moment and cross-moment identities gives

$$\widehat{\Delta R}^H = Q(p_1^2 - p_0^2) - 2Q(Yq)$$

$$\widehat{\Delta R}^H = (v_1 - v_0) + (m_1^2 - m_0^2) - 2\{\mathrm{Cov}_Q(Y,q) + m_Y(m_1 - m_0)\}$$

$$\widehat{\Delta R}^H = (m_1 - m_Y)^2 - (m_0 - m_Y)^2 + (v_1 - v_0) - 2\mathrm{Cov}_Q(Y,q).$$

These terms are the mean-bias, dispersion and alignment contrasts under $Q$. Multiplying all terms by $\overline{w}(t)$ gives the HT identity.

For integrated HT quantities, multiply each normalized contrast by the empirical weight mass at each horizon before applying the common time weights.

## Remark A1. Common-measure coherence versus efficiency

Let $P_n$ denote the unweighted empirical mean and let $Q,q,m_Y$ be as above. An exactly additive hybrid has components

$$\begin{aligned}\widehat{\Delta M}_h = (P_np_1 - m_Y)^2 - (P_np_0 - m_Y)^2, \widehat{\Delta D}_h = \mathrm{Var}_{P_n}(p_1) - \mathrm{Var}_{P_n}(p_0), \widehat{\Delta L}_h \\ = -2\{Q(Yq) - m_YP_nq\}.\end{aligned}$$

Their sum is $P_n(p_1^2 - p_0^2) - 2Q(Yq)$, which differs from the common-measure total by $(P_n - Q)(p_1^2 - p_0^2)$. Under the conditions of Proposition A2, both measures converge to the population expectation for bounded functions of X, so this difference converges in probability to zero. The two totals consistently estimate the same population Brier-risk contrast but are different finite-sample statistics. The common-measure choice retains the normalized IPCW total and a covariance evaluated under one probability measure. For fixed prediction rules, the hybrid dispersion contrast does not depend on the censoring model, whereas its alignment contribution generally is not a covariance under a single empirical measure. Neither identity establishes an efficiency ordering; under misspecification the unweighted dispersion contrast avoids weight-induced distortion, but the total need not be less biased.

## Proposition A2. Consistency under right censoring

Assume iid observations, $T \perp C|Z$, and $X$ measurable given $Z$. On $\mathcal{U} = [0,\tau_U] \times \mathcal{Z}$, where $\mathcal{Z}$ is the relevant covariate support, assume $\inf_{(u,z)\in\mathcal{U}} G(u|z) \geq \epsilon > 0$ and $a_n = \sup_{(u,z)\in\mathcal{U}} \left|\hat{G}(u|z) - G(u|z)\right| \xrightarrow{p} 0$. For rules taking values in $[0,1]$ that are fixed or trained independently of evaluation, the normalized IPCW estimators of $\Delta R(t),\Delta M(t),\Delta D(t),\Delta L(t)$ are consistent at each fixed horizon. For independent training, condition on the trained rules. For marginal weights, $C \perp (T,X)$ is sufficient.

***Proof***

Let $h_t(Y_t,Z)$ denote any bounded function needed for the horizon-t moments whose baseline-dependent part is Z-measurable. Because X is contained in Z, this class includes the functions used to recover $Y_t$, $p_k(t,X)$, $p_k(t,X)^2$, $Y_t\{p_1(t,X)-p_0(t,X)\}$, and the squared-error contrast. Write $G(u \mid Z) = P(C > u \mid Z)$, so its left limit satisfies $G(u- \mid Z) = P(C \geq u \mid Z)$. The observable IPCW contribution is

I(T≤t) I(C≥T) h�(1,Z)/G(T− | Z) + I(T>t) I(C>t) h�(0,Z)/G(t | Z).

Conditional expectation given $(T,Z)$ recovers $h_t(Y_t,Z)$ by $T \perp C|Z$, so $E(W_t h_t) = E(h_t)$ and $E(W_t) = 1$. With probability tending to one, $\inf_{\mathcal{U}} \hat{G} \geq \epsilon/2$, hence $\sup_{\mathcal{U}} \left|1/\hat{G} - 1/G\right| \leq 2a_n/\epsilon^2 = o_p(1)$, also for left limits at event times. Since all required moments are bounded, replacing $G$ by $\hat{G}$ changes each weighted mean by $o_p(1)$. The law of large numbers gives convergence of the numerator and of the weight mass, whose limit is one. Slutsky’s theorem then gives the component limits. For marginal weighting the same argument conditions on $(T,X)$.

## Corollary A1. Integrated decomposition

For any common nonnegative time-weighting function with unit integral on the evaluation interval, integrating the pointwise identity gives $\Delta\mathrm{IBR} = \Delta\mathrm{IM} + \Delta\mathrm{ID} + \Delta\mathrm{IL}$. With uniform weighting each quantity is the interval average of its horizon-specific counterpart.

### *Proof*

Integrate the pointwise identity and use linearity of integration.

## Corollary A2. Fixed-grid empirical identity and consistency

On a fixed finite prespecified grid $\mathcal{T}$, apply the normalized trapezoidal operator $\mathcal{A}_{\mathcal{T}}$ of Section 2.3.3 to each curve. The resulting estimators are exactly additive up to rounding. Under Proposition A2 they converge in probability to the corresponding population trapezoidal sums.

### *Proof*

Apply the same linear operator to the identity in Proposition A1 at each node. By Proposition A2 each of the finitely many node estimates converges in probability. Their fixed weighted sum therefore converges to the weighted sum of their population limits. A fixed grid need not integrate a continuous-time curve exactly.

## Proposition A3. Limiting moment distortion under censoring-model misspecification

Assume the conditions of Proposition A2, except that the estimated censoring survival converges uniformly to a possibly misspecified positive function $G^*$ that is bounded away from zero on the relevant support. Write G for the true conditional censoring survival. At a fixed horizon t, let $a_t(T,Z) = G(T- \mid Z)/G^*(T- \mid Z)$ if $T \le t$, and $G(t \mid Z)/G^*(t \mid Z)$ if $T > t$. For every bounded function $h = h_t(Y_t,Z)$ needed in the decomposition, the normalized IPCW moment converges in probability to $Q_t(h) = E(a_t h)/E(a_t)$, provided $E(a_t) > 0$. Thus

$$Q_t(h) - E(h) = Cov(a_t,h)/E(a_t).$$

If $b_r$, $b_m$, $b_D$, and $b_l$ denote the differences between the corresponding limiting contrasts under $Q_t$ and their intended full-data contrasts, then $b_r = b_m + b_D + b_l$. The same equality holds for fixed-grid integrated biases.

## Proof

Conditional on $(T,Z)$, the conditional independent censoring assumption implies that the expectation of the IPCW contribution using $G^*$ equals $a_t h$. Setting $h = 1$ gives $E(a_t)$. The uniform convergence and lower bound on $G^*$ make replacement of estimated weights by their limits asymptotically negligible. The law of large numbers and continuous mapping yield the ratio limit. Subtracting $E(h)$ gives the covariance expression. The algebraic decomposition holds under both $Q_t$ and the intended full-data probability measure, so subtraction gives the bias identity; the common linear integration operator preserves it. $Q_t$ may vary across horizons.

## Corollary A3. Exact component-wise limiting biases

Under Proposition A3, suppress the horizon index and write $Y = Y_t$ and $p_k = p_k(t,X)$, for $k = 0, 1$. Define the moment distortion $\delta(h) = Q(h) - E(h)$, and use the notation

$$\mu_k = E(p_k), \; \pi = E(Y), \; q = p_1 - p_0,$$

$$e_k = \mu_k - \pi, \; v_k = \delta(p_k), \; u_k = v_k - \delta(Y).$$

For the rule-1-minus-rule-0 contrasts, the limiting biases defined in Proposition A3 are exactly

$$b_M = 2e_1u_1 + {u_1}^2 - 2e_0u_0 - {u_0}^2,$$

$$b_D = \delta({p_1}^2 - {p_0}^2) - 2\mu_1v_1 + 2\mu_0v_0 - {v_1}^2 + {v_0}^2,$$

$$b_L = -2\{\delta(Yq) - \pi\delta(q) - E(q)\delta(Y) - \delta(Y)\delta(q)\}.$$

The total limiting bias also admits the direct representation

$$b_R = \delta({p_1}^2 - {p_0}^2 - 2Yq) = b_M + b_D + b_L.$$

## Proof

Under Q, the signed mean error for rule k is $e_k + u_k$, and its prediction mean is $\mu_k + v_k$. Subtracting the corresponding full-data squared mean errors and variances gives the first two expressions. Since $Q(Yq) - Q(Y)Q(q)$ equals $Cov(Y,q) + \delta(Yq) - \pi\delta(q) - E(q)\delta(Y) - \delta(Y)\delta(q)$, subtracting the full-data alignment contrast gives the third expression. Expanding the paired squared-error difference for the same outcome Y gives the direct expression for the total bias. The decomposition under the two measures establishes its equality to the sum of the component biases.

These expressions are exact differences between probability limits and the intended population contrasts, not finite-sample bias formulas or first-order approximations. If both full-data signed mean errors vanish, the mean-bias distortion reduces to the difference of squared error distortions. From Proposition A3, the total limiting bias is zero if and only if the censoring tilt is uncorrelated with the paired squared-error difference; this does not require each component bias to be zero. Applying the common fixed-grid integration operator to the horizon-specific biases preserves their additivity and permits cancellation across horizons as well as across components.

**Remark A2. First-order degeneracy of the mean-bias contrast**

Let $e_k = E(p_k) - E(Y_t)$ and suppose both $e_1$ and $e_0$ vanish. If the joint limit of the square-root-n scaled estimated errors is Gaussian with components $Z_1$ and $Z_0$, the n-scaled mean-bias contrast converges in distribution to $Z_1^2 - Z_0^2$, by the continuous mapping theorem. The analogous result for a fixed-grid integrated contrast requires joint convergence across the grid and gives the corresponding weighted sum of quadratic terms. This argument does not establish the validity of conventional bootstrap intervals at degeneracy.